\documentclass[prl,twocolumn,nofootinbib,floatfix]{revtex4-2}
\usepackage{amsmath,amssymb,bm,graphicx,xcolor}
\usepackage{longtable}
\usepackage{amsthm}
\usepackage{tikz}

\usepackage[hidelinks]{hyperref}
\usepackage{xurl}
\usepackage{dsfont}
\newcommand{\abCanonSpread}{0.00031}
\newcommand{\abKspread}{0.08}
\newcommand{\abRandomAbs}{0.36}
\newcommand{\abRandomMaxLarge}{0.39}
\newcommand{\abRatioLarge}{0.45}
\newcommand{\abRatioSmall}{0.58}
\newcommand{\abVmax}{189{,}284}
\newcommand{\aboveQCmax}{6.1}
\newcommand{\aboveQCmin}{2.4}
\newcommand{\alphaInd}{0.997}
\newcommand{\alphaHi}{1.08}
\newcommand{\alphaLo}{0.92}
\newcommand{\cuspDecades}{3}
\newcommand{\cuspDeltaMax}{0.17}
\newcommand{\cuspDeltaMin}{1.5\times10^{-4}}
\newcommand{\dtwelveCDslope}{2.6}
\newcommand{\dtwelveSlope}{2.00}
\newcommand{\flipOneLower}{11}
\newcommand{\flipOneN}{24}
\newcommand{\flipOneRaise}{13}
\newcommand{\fvABCount}{10}
\newcommand{\fvABSlope}{0.13}
\newcommand{\fvABVmax}{1{,}183}
\newcommand{\fvABVmin}{901}
\newcommand{\fvPenSlope}{0.17}
\newcommand{\fvPenVmax}{1{,}237}
\newcommand{\fvPenVmin}{959}
\newcommand{\hFourAlphaBone}{0.96}
\newcommand{\hFourAlphaBtwo}{0.90}
\newcommand{\hFourOverDeltaBtwoMax}{0.55}
\newcommand{\hFourOverDeltaBtwoMin}{0.28}
\newcommand{\hFourOverDeltaMax}{0.455}
\newcommand{\hFourOverDeltaMin}{0.187}
\newcommand{\haghpanahConv}{0.551}
\newcommand{\isoABmax}{0.24}
\newcommand{\isoABmin}{0.10}
\newcommand{\isoPellHi}{0.08}
\newcommand{\isoPellLo}{0.05}
\newcommand{\isoPenmax}{0.21}
\newcommand{\isoPenmin}{0.15}
\newcommand{\kappaBtwoMax}{0.41}
\newcommand{\kappaBtwoMin}{0.35}
\newcommand{\lossIndHundred}{2.5}
\newcommand{\lossIndThousand}{25.3}
\newcommand{\meshFourEight}{0.03}
\newcommand{\meshTwoEightHi}{0.46}
\newcommand{\meshTwoEightLo}{0.41}
\newcommand{\meshTwoEightN}{4}
\newcommand{\meshTwoEightWord}{four}
\newcommand{\meshTwoFourHi}{0.52}
\newcommand{\meshTwoFourLo}{0.37}
\newcommand{\meshTwoFourN}{13}
\newcommand{\nAboveQC}{7}
\newcommand{\nSlopesUniq}{69}
\newcommand{\nWindowInd}{48}
\newcommand{\objDh}{0.21}
\newcommand{\objDp}{2.1}
\newcommand{\objNcells}{34}
\newcommand{\pcPeriodicMax}{0.849}
\newcommand{\pcQC}{0.7998}
\newcommand{\pcSquare}{0.552}
\newcommand{\penEtwoRatio}{0.02}
\newcommand{\penRatioLarge}{0.43}
\newcommand{\penRatioSmall}{0.54}
\newcommand{\penVmax}{30{,}254}
\newcommand{\phiTwoCellN}{309--767}
\newcommand{\phiTwoEqMin}{98}
\newcommand{\pzAccBeta}{0.2}
\newcommand{\pzAccEdges}{300}
\newcommand{\pzBAbP}{0.52}
\newcommand{\pzBAbPHi}{0.59}
\newcommand{\pzBAbPLo}{0.46}
\newcommand{\pzBAbS}{0.19}
\newcommand{\pzBAbSHi}{0.29}
\newcommand{\pzBAbSLo}{0.08}
\newcommand{\pzBPenP}{1.42}
\newcommand{\pzBPenPHi}{1.53}
\newcommand{\pzBPenPLo}{1.32}
\newcommand{\pzBPenS}{0.07}
\newcommand{\pzBPenSHi}{0.13}
\newcommand{\pzBPenSLo}{0.004}
\newcommand{\pzBdnAbP}{0.212}
\newcommand{\pzBdnAbS}{0.081}
\newcommand{\pzBdnPenP}{0.603}
\newcommand{\pzBdnPenS}{0.057}
\newcommand{\pzBetaAb}{0.6}
\newcommand{\pzBetaPen}{0.8}
\newcommand{\pzBfoldHi}{0.801}
\newcommand{\pzBfoldLo}{0.788}
\newcommand{\pzBnAbP}{20}
\newcommand{\pzBnAbS}{12}
\newcommand{\pzBnPenP}{17}
\newcommand{\pzBnPenS}{13}
\newcommand{\pzBoffAbP}{48}
\newcommand{\pzBoffAbS}{17}
\newcommand{\pzBoffPenP}{33}
\newcommand{\pzBoffPenS}{0.46}
\newcommand{\pzBposAbP}{20}
\newcommand{\pzBposAbS}{9}
\newcommand{\pzBposPenP}{17}
\newcommand{\pzBposPenS}{11}
\newcommand{\pzBratioAb}{2.7}
\newcommand{\pzBratioPen}{20.8}
\newcommand{\pzDAb}{\ensuremath{-}0.116}
\newcommand{\pzDAbHi}{\ensuremath{-}0.084}
\newcommand{\pzDAbL}{\ensuremath{-}0.143}
\newcommand{\pzDAbLHi}{\ensuremath{-}0.107}
\newcommand{\pzDAbLLo}{\ensuremath{-}0.174}
\newcommand{\pzDAbLo}{\ensuremath{-}0.147}
\newcommand{\pzDPen}{\ensuremath{-}0.067}
\newcommand{\pzDPenHi}{\ensuremath{-}0.031}
\newcommand{\pzDPenLo}{\ensuremath{-}0.099}
\newcommand{\pzDemAb}{12.4}
\newcommand{\pzDemAbL}{20.4}
\newcommand{\pzDemPen}{16.5}
\newcommand{\pzDemUAb}{11.0}
\newcommand{\pzDemUAbL}{14.0}
\newcommand{\pzDemUPen}{15.5}
\newcommand{\pzEdgeStatesAb}{1{,}602}
\newcommand{\pzEdgeStatesPen}{1{,}860}
\newcommand{\pzEdges}{14{,}256}
\newcommand{\pzEdgesAb}{8{,}136}
\newcommand{\pzEdgesPen}{6{,}120}
\newcommand{\pzEnrAb}{2.3}
\newcommand{\pzEnrAbHi}{2.6}
\newcommand{\pzEnrAbL}{5.5}
\newcommand{\pzEnrAbLHi}{5.9}
\newcommand{\pzEnrAbLLo}{4.9}
\newcommand{\pzEnrAbLo}{2.0}
\newcommand{\pzEnrMax}{5.5}
\newcommand{\pzEnrMin}{2.1}
\newcommand{\pzEnrPen}{2.1}
\newcommand{\pzEnrPenHi}{2.4}
\newcommand{\pzEnrPenLo}{1.9}
\newcommand{\pzFlipAb}{0.212}
\newcommand{\pzFlipPen}{0.238}
\newcommand{\pzFlipRatioLAb}{0.998}
\newcommand{\pzFlipRatioLPen}{1.000}
\newcommand{\pzFlipVarLAb}{0.387}
\newcommand{\pzFlipVarLPen}{0.495}
\newcommand{\pzFlipVarUAb}{0.540}
\newcommand{\pzFlipVarUPen}{0.607}
\newcommand{\pzKAb}{0.207}
\newcommand{\pzKAbL}{0.230}
\newcommand{\pzKPen}{0.151}
\newcommand{\pzKUAb}{0.140}
\newcommand{\pzKUAbL}{0.127}
\newcommand{\pzKUPen}{0.102}
\newcommand{\pzKappa}{30}
\newcommand{\pzLAb}{0.48}
\newcommand{\pzLawObsAb}{0.81}
\newcommand{\pzLawObsAbL}{0.72}
\newcommand{\pzLawObsPen}{0.87}
\newcommand{\pzLawPredAb}{0.72}
\newcommand{\pzLawPredAbL}{0.61}
\newcommand{\pzLawPredPen}{0.84}
\newcommand{\pzLmax}{0.48}
\newcommand{\pzLmin}{0.38}
\newcommand{\pzLowAb}{\ensuremath{-}0.204}
\newcommand{\pzLowAbHi}{\ensuremath{-}0.165}
\newcommand{\pzLowAbLo}{\ensuremath{-}0.239}
\newcommand{\pzLowPen}{\ensuremath{-}0.141}
\newcommand{\pzLowPenHi}{\ensuremath{-}0.108}
\newcommand{\pzLowPenLo}{\ensuremath{-}0.173}
\newcommand{\pzLowVarAb}{0.50}
\newcommand{\pzLowVarPen}{0.70}
\newcommand{\pzMoneAb}{0.31}
\newcommand{\pzMoneAbL}{0.06}
\newcommand{\pzMoneMax}{0.32}
\newcommand{\pzMonePen}{0.15}
\newcommand{\pzN}{24}
\newcommand{\pzOlsPhiAb}{\ensuremath{-}0.17}
\newcommand{\pzOlsPhiAbHi}{\ensuremath{-}0.12}
\newcommand{\pzOlsPhiAbL}{\ensuremath{-}0.10}
\newcommand{\pzOlsPhiAbLHi}{0.76}
\newcommand{\pzOlsPhiAbLLo}{\ensuremath{-}0.59}
\newcommand{\pzOlsPhiAbLo}{\ensuremath{-}0.22}
\newcommand{\pzOlsPhiPen}{\ensuremath{-}0.26}
\newcommand{\pzOlsPhiPenHi}{\ensuremath{-}0.20}
\newcommand{\pzOlsPhiPenLo}{\ensuremath{-}0.32}
\newcommand{\pzOlsXAb}{\ensuremath{-}0.80}
\newcommand{\pzOlsXAbHi}{\ensuremath{-}0.66}
\newcommand{\pzOlsXAbL}{\ensuremath{-}0.95}
\newcommand{\pzOlsXAbLHi}{\ensuremath{-}0.12}
\newcommand{\pzOlsXAbLLo}{\ensuremath{-}1.49}
\newcommand{\pzOlsXAbLo}{\ensuremath{-}0.94}
\newcommand{\pzOlsXPen}{\ensuremath{-}0.92}
\newcommand{\pzOlsXPenHi}{\ensuremath{-}0.81}
\newcommand{\pzOlsXPenLo}{\ensuremath{-}1.03}
\newcommand{\pzPeakAb}{24/24}
\newcommand{\pzPeakAbL}{23/24}
\newcommand{\pzPeakExpAb}{7.0}
\newcommand{\pzPeakExpAbL}{3.8}
\newcommand{\pzPeakExpPen}{9.8}
\newcommand{\pzPeakPen}{24/24}
\newcommand{\pzPhiLAb}{0.29}
\newcommand{\pzPhiLAbL}{0.16}
\newcommand{\pzPhiLPen}{0.41}
\newcommand{\pzPhiLmax}{0.41}
\newcommand{\pzPhiLmin}{0.16}
\newcommand{\pzPhiUAb}{0.99}
\newcommand{\pzPhiUAbL}{0.99}
\newcommand{\pzPhiUPen}{1.00}
\newcommand{\pzPhiUmax}{1.00}
\newcommand{\pzPhiUmin}{0.99}
\newcommand{\pzRhoPhiAb}{0.10}
\newcommand{\pzRhoPhiAbL}{0.47}
\newcommand{\pzRhoPhiPen}{0.23}
\newcommand{\pzRotLAb}{0.254}
\newcommand{\pzRotLPen}{0.206}
\newcommand{\pzRotUAb}{0.322}
\newcommand{\pzRotUPen}{0.184}
\newcommand{\pzSweepLAb}{1{,}500}
\newcommand{\pzSweepLAbL}{3{,}000}
\newcommand{\pzSweepLPen}{3{,}000}
\newcommand{\pzSweepUAb}{1{,}500}
\newcommand{\pzSweepUAbL}{4{,}000}
\newcommand{\pzSweepUPen}{3{,}000}
\newcommand{\pzUAb}{0.59}
\newcommand{\pzURAb}{\ensuremath{-}0.094}
\newcommand{\pzURAbHi}{\ensuremath{-}0.053}
\newcommand{\pzURAbLo}{\ensuremath{-}0.134}
\newcommand{\pzURPen}{\ensuremath{-}0.043}
\newcommand{\pzURPenHi}{\ensuremath{-}0.004}
\newcommand{\pzURPenLo}{\ensuremath{-}0.081}
\newcommand{\pzUmax}{0.59}
\newcommand{\pzUmin}{0.51}
\newcommand{\pzVAb}{1{,}393}
\newcommand{\pzVAbL}{8{,}119}
\newcommand{\pzVPen}{1{,}686}
\newcommand{\pzVarAb}{0.964}
\newcommand{\pzVarAbL}{1.205}
\newcommand{\pzVarPen}{1.267}
\newcommand{\pzXLAb}{4.4}
\newcommand{\pzXLAbL}{5.8}
\newcommand{\pzXLPen}{3.4}
\newcommand{\pzXUAb}{2.7}
\newcommand{\pzXUAbL}{3.3}
\newcommand{\pzXUPen}{2.5}
\newcommand{\pzXcB}{7\times10^{-6}}
\newcommand{\pzXcRerun}{1.1\times10^{-4}}
\newcommand{\pzXcRerunN}{16}
\newcommand{\pzXfitMax}{3.15}
\newcommand{\pzXupAb}{63}
\newcommand{\pzXupAbL}{78}
\newcommand{\pzXupMax}{78}
\newcommand{\pzXupMin}{36}
\newcommand{\pzXupPen}{36}
\newcommand{\pzZrmsAb}{0.71}
\newcommand{\pzZrmsPen}{0.76}
\newcommand{\repElastic}{2A_1\oplus E_2\oplus B_1\oplus B_2}
\newcommand{\repPhason}{E_2\oplus B_1\oplus B_2}
\newcommand{\rhoWindowInd}{\ensuremath{-}0.93}
\newcommand{\surveyBias}{0.47}
\newcommand{\surveyBiasMin}{0.23}
\newcommand{\tDesFlip}{43}
\newcommand{\tDesMod}{0.77}
\newcommand{\tDesRatio}{56}
\newcommand{\tDesRho}{0.125}
\newcommand{\tDesSigOrd}{$9.2\times10^{-5}$}
\newcommand{\tDesSigRand}{$5.2\times10^{-5}$}
\newcommand{\tDesThick}{4.1}
\newcommand{\tDesUniAniso}{12.7}
\newcommand{\tFourDelAb}{0.18}
\newcommand{\tFourDelPen}{0.19}
\newcommand{\tFourNab}{29}
\newcommand{\tFourNewAb}{0.94}
\newcommand{\tFourNewPen}{0.74}
\newcommand{\tFourNpen}{18}
\newcommand{\tMeshIsoA}{0.10--0.24}
\newcommand{\tMeshIsoB}{0.11--0.27}
\newcommand{\tNfoldHi}{1.30}
\newcommand{\tNfoldLo}{1.13}
\newcommand{\tNfoldMean}{0.553}
\newcommand{\tNpenFold}{31}
\newcommand{\tNpenLin}{43}
\newcommand{\tNrotHi}{0.77}
\newcommand{\tNrotLo}{0.54}
\newcommand{\tSixFfour}{0.06}
\newcommand{\tSixFone}{0.87}
\newcommand{\tSixFthree}{0.93}
\newcommand{\tSixFthreeN}{36}
\newcommand{\tSlendA}{0.46}
\newcommand{\tSlendB}{0.57}
\newcommand{\tSlendC}{0.75}
\newcommand{\tSlendD}{0.86}
\newcommand{\tSlendHfour}{19.4}
\newcommand{\tTwoBiasHi}{0.14}
\newcommand{\tTwoBiasLo}{0.04}
\newcommand{\tTwoC}{0.192}
\newcommand{\tTwoMAE}{0.061}
\newcommand{\tTwoRsqAB}{0.87}
\newcommand{\tTwoRsqPen}{0.82}
\newcommand{\tTwoRsqPooled}{0.85}
\newcommand{\xvalMax}{0.044}
\newcommand{\xvalMin}{0.017}

\newcommand{\papertitle}{Phason Strain and Linear Buckling of Quasicrystalline Frames}

\begin{document}
\title{\papertitle}
\author{Joohan Nam}
\email{joohan.nam@mailbox.tu-dresden.de}
\affiliation{Technische Universit\"at Dresden, Dresden, Germany}
\begin{abstract}For a macroscopic mode with an analytic tangent response, only fourfold phasons split the pressure threshold of eightfold and tenfold quasicrystalline beam frames at first order. Phase averages support this on a diagonal twofold path, but an axial path shows a sign-changing remainder of first-order size. At slenderness 0.03, random tilings localize the critical mode on the most compressed struts. The mean linear threshold falls to about half the ordered value at the largest sizes, while its product with the largest strut force is nearly constant, as for Euler buckling of a restrained strut.
\end{abstract}
\maketitle
Architected frames derive their mechanical function from geometry \cite{bertoldi_flexible_2017}, and quasicrystalline frames offer geometries with noncrystallographic symmetry. Quasicrystalline, periodic and random tilings of a fixed set of tiles all lift to surfaces in one higher-dimensional lattice \cite{baake_guide_2002,baake_guide_2016}, and the eightfold or tenfold symmetry of the quasicrystal makes its long-wave elasticity isotropic \cite{levine_elasticity_1985,hu_symmetry_2000,ding_generalized_1993}. Bar-jointed models of such tilings show Maxwell counting \cite{stenull_penrose_2014}, topological floppy modes \cite{zhou_topological_2019} and exact flexes \cite{power_parallelogram_2021}. Beam lattices of quasiperiodic tilings are stretching- or bending-dominated depending on the pattern \cite{somera_quasi-periodic_2022}, and their dual architectures buckle in a distributed way under uniaxial compression \cite{rosa_enhanced_2025}.

The stability of such frames under pressure is governed by the loaded tangent stiffness and by the first mode that softens, which can be collective or local \cite{triantafyllidis_comparison_1993,ohno_microscopic_2002}. In an ordered periodic approximant of the eightfold quasicrystal, the fourfold part of the zero-load elastic tensor is 0.094\% of its isotropic shear part, whereas the uniaxial threshold has an eightfold variation of \tDesUniAniso\% with the load direction, peak to peak \cite{SM}. Because hydrostatic pressure is isotropic, any directional splitting of the threshold under pressure must originate in the tiling. The phason representations of the elastic tensor are known \cite{levine_elasticity_1985,hu_symmetry_2000,ding_generalized_1993}, but how they constrain the pressure threshold, and how disorder of the same tiles changes it, has not been determined.

Here we show that, for a macroscopic transverse instability with an analytic tangent response, only the fourfold components of a uniform phason strain, $B_1\oplus B_2$ in eightfold and $E_4\oplus E_4$ in tenfold frames, split the pressure threshold at first order. On the axis-aligned twofold path, the phase-averaged splitting remains of first order, at 0.1 to 0.3 of the fourfold splitting from the 2/3 to the 5/7 approximant; it then changes sign and is 7\% of the fourfold splitting at 29/41, the smallest amplitude computed. Random tilings, the end states of long flip chains, carry a nonuniform phason strain that localizes the critical mode and lowers the mean linear threshold to about half the ordered value at the largest sizes. A coordinate of the internal-space geometry, fitted on eightfold tilings only, tracks the mean thresholds of eightfold and tenfold test tilings across the tested disorder levels.

\begin{figure}[t]\centering
\includegraphics[width=\columnwidth]{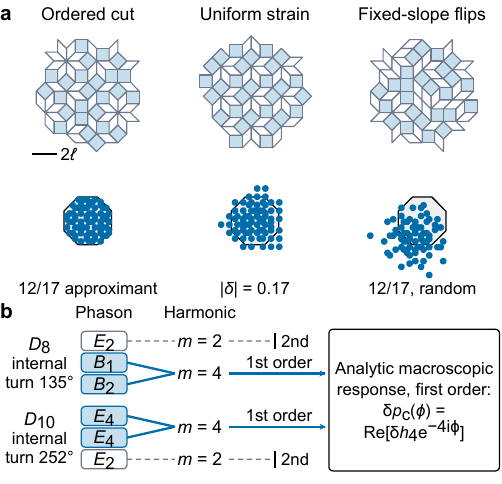}
\caption{Uniform and nonuniform phason strain. (a) Ammann--Beenker tiles as the ordered 12/17 cut, the 1/1 cut with uniform phason strain, and a random tiling, with the internal-space lifts of each patch below (outer panels with the acceptance window of the ordered cell). (b) Phason representations of $D_8$ and $D_{10}$, their angular harmonic $m$, and the internal rotation of the generator. Components with $m=4$ split the transverse threshold at first order, whereas the analytic $E_2$ response enters the fourfold harmonic only at second order. Under $D_{10}$ one $E_4$ copy lies in the internal plane and the other along the remaining internal axis.}
\label{fig:setup}
\end{figure}

\emph{Tilings and frames.} We fix the Ammann--Beenker edge star \cite{beenker_algebraic_1982,socolar_simple_1989}, the projections of the four basis vectors of $\mathbb Z^4$ at $0^\circ$, $45^\circ$, $90^\circ$ and $135^\circ$. Planes spanned by two vectors of $\mathbb Z^4$ cut out periodic tilings of squares and $45^\circ$ rhombi, and the quasicrystal is the unique eightfold plane \cite{bedaride_no_2015,baake_guide_2016}. Each vertex lifts to $\mathbb Z^4$, and its projection onto the internal plane gives its internal-space position (Fig.~\ref{fig:setup}(a)). A uniform phason strain $S$ tilts the cut and shifts the lifts linearly with position. The Pell approximants $p/q$, with $p/q\to1/\sqrt2$, are periodic cuts that approach the quasicrystal along a $B_1$ path, and cells on other paths are labeled by the Pell cell of the same phason amplitude. Tile flips at fixed mean slope instead bend the cut into a stepped surface, a nonuniform phason strain that leaves the period and the mean slope unchanged. Penrose tilings are cut from $\mathbb Z^5$ in the same way \cite{de_bruijn_algebraic_1981}.

Each tiling becomes a frame of identical Euler--Bernoulli beams of unit length $\ell$, with rigid joints and a circular section of radius $r$, under hydrostatic pressure (Appendix~B). We call $r/\ell$ the slenderness, smaller for more slender struts, and set it to 0.03 unless stated otherwise. The linear threshold $p_c$ is the lowest pressure at which the reference stiffness, reduced by the geometric stiffness of the axial prestress on the undeformed geometry, becomes singular for some Bloch mode \cite{haghpanah_buckling_2014}. Pressures are given in units of $\pi^2EI/\ell^3$, the Euler load of one edge per unit length, with $E$ the Young's modulus and $I$ the second moment of area. For a long-wave transverse mode in direction $\phi$ we fit
\begin{equation}
 p_c(\phi)=c_0+\mathrm{Re}\bigl[h_2e^{-2i\phi}+h_4e^{-4i\phi}\bigr],
 \label{eq:harm}
\end{equation}
where $c_0$ is the angular mean and $|h_4|$ the fourfold splitting. The Pell approximants approach an estimated limit of \pcQC{} from below at two elements per edge. Among \nSlopesUniq{} periodic tilings with struts of one size, seven rhombus-rich ones exceed it by 1.6--6.0\% after refinement, and at equal relative density square-rich tilings do instead, so the quasicrystal does not maximize the threshold \cite{SM}.

\emph{Selection by symmetry.} At the quasicrystal the point group $D_8$ makes the tangent stiffness isotropic. Under $D_8$ the phason strains decompose as $\repPhason$ and the elastic tensor as $\repElastic$ \cite{hu_symmetry_2000,ding_generalized_1993} (Fig.~\ref{fig:setup}(b)). Since the transverse strain $e=\tfrac12(m\otimes n+n\otimes m)$ of a long-wave mode with direction $n$ and polarization $m\perp n$ is traceless, the material part of its stiffness, $c_T=e:C:e$, contains only the angular harmonics zero and four,
\begin{equation}
 c_T(\phi)=\tfrac14(C_{11}+C_{22})+\tfrac14(C_{22}-C_{11})\cos4\phi-\tfrac12C_{12}\sin4\phi,
 \label{eq:cT}
\end{equation}
with $C_{\alpha\beta}$ the components in the traceless basis of Appendix~A, while the geometric term of a hydrostatic prestress is the same in every direction. If the transverse branch is simple and its stiffness $\tau_0$ crosses zero with a nonzero pressure derivative, the first-order shift $\delta\tau_T$ of the transverse stiffness gives
\begin{equation}
 \delta p_c(\phi)=-\delta\tau_T(\phi)/\partial_p\tau_0,
 \label{eq:shift}
\end{equation}
with the same angular content as $c_T$. This content holds for any two-dimensional tensor, whereas symmetry determines which phason strains couple to the fourfold harmonic. By equivariance only those that carry a fourfold irreducible representation split the threshold at first order, $B_1\oplus B_2$ under $D_8$ and the two $E_4$ copies under $D_{10}$. For cut tilings, whose single window offsets break the point group, this applies to the average over offsets. A twofold $E_2$ phason enters only at second order, because the symmetric square of $E_2$ contains the fourfold representations. The rule constrains the analytic tangent response of a macroscopic transverse branch. Because cut tilings are not analytic in the phason strain, symmetry still allows a nonanalytic first-order remainder.

\begin{figure}[t]\centering
\includegraphics[width=\columnwidth]{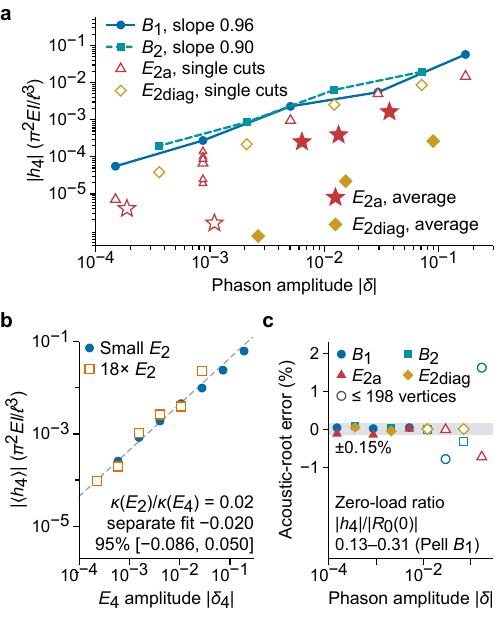}
\caption{Directional response to uniform phason strain. (a) Fourfold splitting $|h_4|$ against phason amplitude $|\delta|$ in Ammann--Beenker frames, on $B_1$ and $B_2$ paths and for single cuts, at a fixed generic window offset and at five more offsets at 12/17, on the $E_2$ paths along the axis ($E_{2a}$) and the diagonal ($E_{2\mathrm{diag}}$). Stars give the phase average $|\mathrm{Re}\langle h_4\rangle|$ over the phason torus on the $E_{2a}$ path at four elements per edge, exact from 2/3 to 12/17 and, at 29/41, the 200-offset two-element mean corrected by the paired four-element shift of 40 offsets, with its standard error. Diamonds give the exact $E_{2\mathrm{diag}}$ average $|\langle h_4\rangle|$ at four elements from 1/1 to 5/7; single cuts use two elements. Open stars are negative, and averages are displaced to the right for visibility. (b) Penrose cells of equal $E_4$ amplitude $|\delta_4|$ and different $E_2$ amplitude, two-element averages; the dashed line is the fitted linear $E_4$ response, and $\kappa(E_2)/\kappa(E_4)$ is the ratio of the linear $E_2$ and $E_4$ coefficients. (c) Relative error of $|h_4|$ from the acoustic root of the loaded tangent for 18 eightfold cells, open for cells of at most 198 vertices; the band marks $\pm0.15\%$.}
\label{fig:select}
\end{figure}

\emph{Eightfold frames.} The $B_1$ and $B_2$ paths show the allowed linear splitting (Fig.~\ref{fig:select}(a)). Along the $B_1$ path, $|h_4|$ grows with an exponent of \hFourAlphaBone{} over \cuspDecades{} decades of phason amplitude $|\delta|$, with $|h_4|/|\delta|$ between \hFourOverDeltaMin{} and \hFourOverDeltaMax{} and no trend with cell size. Along $B_2$ the single-cut exponent is \hFourAlphaBtwo, and the phase average of the splitting per unit amplitude is 0.43 to 0.49 from 1/1 to 12/17 at two elements. Individual $E_2$ cuts split the threshold with a sign set by the offset of the acceptance window, at 12/17 by up to 0.65 of the $B_1$ splitting at the same amplitude. Averaging over the phason torus, the uniform measure on window offsets, removes most of this splitting. On the axial $E_{2a}$ path, at four elements per edge, the exact average is 0.30, 0.10, 0.11 and $-0.006$ of the $B_1$ value at 2/3, 9/13, 5/7 and 12/17, and at 29/41 the 200-offset mean at two elements, corrected by the paired shift of 40 offsets at four, gives $-0.072\pm0.004$. Eight elements change the exact values at 2/3, 5/7 and 12/17 by at most 0.0022 without a sign change \cite{SM}. Per unit amplitude the average is 0.04 to 0.06 from 2/3 to 5/7, compared with 0.19 to 0.46 for $B_1$ at four elements, and hence of first-order size; at 29/41 it is $-0.027$.
The diagonal path is consistent with the rule. Its single cuts split by 0.09 to 0.11 per unit amplitude, yet the exact phase average per unit amplitude falls from 0.0038 at 1/1 to $3.5\times10^{-4}$ at 5/7, and 200 offsets at two elements give $0.003\pm0.008$ at 12/17 \cite{SM}.

\emph{Tenfold frames.} Penrose cells that carry the in-plane $E_4$ copy show the allowed linear splitting (Fig.~\ref{fig:select}(b)). Cells with equal $E_4$ amplitude and different $E_2$ amplitude give fourfold splittings that agree within the offset scatter, except at the largest amplitude, where the quadratic $E_2$ term appears. A joint fit places the linear $E_2$ coefficient at \penEtwoRatio{} of the $E_4$ coefficient, and a separate fit over the window offsets gives $-0.020$ with a 95\% interval of $-0.086$ to 0.050.

Symmetry does not fix the magnitude (Appendix~A). The acoustic root of the loaded tangent reproduces $|h_4|$ within 0.15\% for cells of at least 239 vertices (Fig.~\ref{fig:select}(c)), and full-zone Bloch scans of the ordered $B_1$ cells at 5/7, 12/17 and 29/41 find no lower branch \cite{SM}.

\emph{Isotropic loss.} In ten cells per class the angular mean $c_0$ lies below the quasicrystal value by \isoABmin--\isoABmax{} (Ammann--Beenker) and \isoPenmin--\isoPenmax{} (Penrose) per unit amplitude, close to linear although an analytic loss would grow as $|\delta|^2$. In \tFourNab{} and \tFourNpen{} further cells the loss correlates with the fraction of local patches absent from the quasicrystal, with rank correlations of \tFourNewAb{} and \tFourNewPen{} against \tFourDelAb{} and \tFourDelPen{} for the amplitude. In cell pairs matched in size, amplitude and phason sector, the low-patch member has the higher $c_0$ for Ammann--Beenker, while for Penrose the difference lies within the offset scatter \cite{SM}. However, Pell cells at 12/17 and 5/7 contain no such patch and lose \isoPellLo--\isoPellHi{} per unit amplitude. In disordered tilings the patch trend reverses: penalized flips that lower the patch content at fixed internal-space variance lower the mean linear threshold, from \pzUAb{} to \pzLAb{} of the ordered value at \pzVAb{} vertices \cite{SM}.

\begin{figure}[t]\centering
\includegraphics[width=\columnwidth]{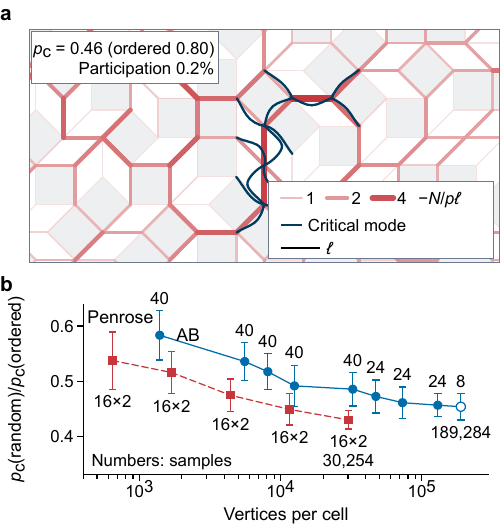}
\caption{Critical mode and threshold of random tilings. (a) Critical mode of a random Ammann--Beenker tiling of 1{,}393 vertices, with arbitrary amplitude. Strut color and width show $-N/(p\ell)$, where $N$ is the axial force, negative in compression. The participation ratio of the mode over all finite-element nodes is 0.2\%. (b) Mean linear threshold of random tilings relative to the ordered threshold at the same period and discretization, with standard deviations and the number of tilings per size. Penrose sizes use two tilings from each of 16 flip chains. Ammann--Beenker sizes other than 1{,}393, 8{,}119 and 47{,}321 are supercells flipped throughout, and the open symbol has eight tilings.}
\label{fig:disorder}
\end{figure}

\emph{Disorder and localization.} Single flips can raise or lower the threshold, but after long flip chains nearly every vertex has a forbidden radius-two neighborhood, and the critical mode becomes a localized beam deformation (Fig.~\ref{fig:disorder}(a)), to which the selection rule no longer applies.

\begin{figure*}[t]\centering
\includegraphics[width=\textwidth]{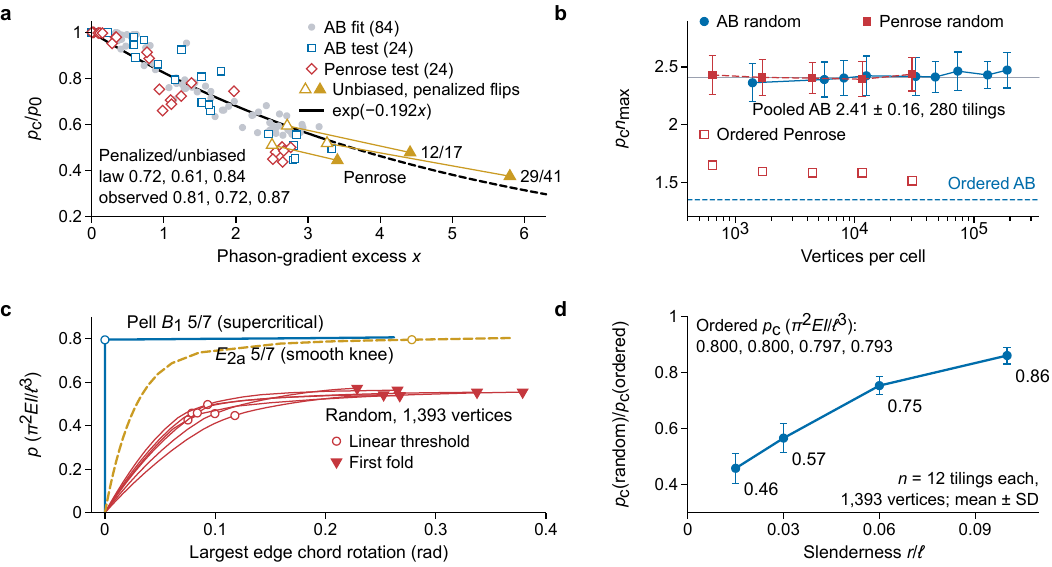}
\caption{Transfer, force concentration and nonlinear paths. (a) $p_c/p_0$ against the phason-gradient excess $x$ (Appendix~C). The curve is Eq.~(\ref{eq:law}) with $c=\tTwoC$, fitted on 84 Ammann--Beenker tilings and applied unchanged to the test tilings, dashed beyond the fitted range of $x$. Triangles join unbiased (open) and penalized (filled) ensembles, and the inset lists their ratios for 12/17, 29/41 and Penrose. (b) $p_cn_{\max}$ of random tilings against cell size, mean and standard deviation; the solid line is the pooled Ammann--Beenker mean, and open squares and the blue dashed line mark ordered frames. (c) Pressure against the largest edge chord rotation for the 5/7 Pell and $E_{2a}$ cuts and six random tilings of 1{,}393 vertices, up to their first fold; circles mark linear thresholds. (d) Random-to-ordered threshold ratio against slenderness.}
\label{fig:scope}
\end{figure*}

The mean localized threshold decreases with system size (Fig.~\ref{fig:disorder}(b)). For random Ammann--Beenker tilings it falls from \abRatioSmall{} to \abRatioLarge{} of the ordered value between 1{,}393 and \abVmax{} vertices, and the means at 73{,}071, 129{,}904 and \abVmax{} vertices agree within their standard errors. For Penrose it falls from \penRatioSmall{} to \penRatioLarge{} between 644 and \penVmax{} vertices and is still decreasing. The localized threshold is set by the most compressed struts. At unit pressure the largest compressive edge force, $n_{\max}=\max(-N/p\ell)$, grows from 5.09 to 6.82 for Ammann--Beenker, while $p_cn_{\max}$ has mean 2.41 and standard deviation 0.16 over 280 random tilings at all nine sizes, versus 1.35 for the ordered frame (Fig.~\ref{fig:scope}(b)). Penrose tilings of 644 to 30{,}254 vertices give 2.39 to 2.44, versus 1.51 to 1.65 for ordered frames \cite{SM}.
The energy of the critical mode concentrates on about four edges, and its largest share lies on one of the five most compressed edges in 68 to 88\% of the tilings at each size up to 47{,}321 vertices. The threshold thus scales as the Euler load of the most compressed strut, with an effective length of $0.64\ell$, between the clamped value $0.5\ell$ and the pinned value $\ell$. Because the largest force grows with size, the threshold may keep decreasing slowly, and its infinite-size limit remains open.

\emph{Transfer across symmetry classes.} The mean threshold across disorder levels follows a coordinate of the internal-space geometry. We fit
\begin{equation}
 p_c/p_0=\exp(-cx)
 \label{eq:law}
\end{equation}
on 84 Ammann--Beenker tilings, where $p_0$ is the ordered threshold at the same period and discretization and $x$ is the largest local phason gradient in excess of the ordered tiling, normalized by its internal-height spread (Appendix~C). With $c=\tTwoC$ held fixed, Eq.~(\ref{eq:law}) gives $R^2=\tTwoRsqAB$ and $R^2=\tTwoRsqPen$ on 24 Ammann--Beenker and 24 Penrose test tilings not used in the fit, pooled over disorder levels (Fig.~\ref{fig:scope}(a)). Lift-only disorder measures give lower point estimates of test $R^2$, and a symmetry-resolved gradient is comparable \cite{SM}. Equation~(\ref{eq:law}) also reproduces the sign of the penalized-flip result. Relative to the unbiased random tilings at the same variance, it predicts ratios of \pzLawPredAb, \pzLawPredAbL{} and \pzLawPredPen{} for the three penalized ensembles, whose computed ratios are \pzLawObsAb, \pzLawObsAbL{} and \pzLawObsPen. Because the penalty also raises $x$ by \pzXupMin--\pzXupMax\% at fixed variance, patch content and $x$ change together. In these ensembles $n_{\max}$ rises by 11 to 30\%, while $p_cn_{\max}$ changes by at most 9\% \cite{SM}.

Equation~(\ref{eq:law}) is a phenomenological relation between disorder level and mean threshold. For random tilings at the end of long flip chains it overestimates the ratio by \tTwoBiasLo--\tTwoBiasHi{} of $p_0$ across the means of three-tiling sets \cite{SM}. It does not capture the scatter within one ensemble, of which the force concentration $1/n_{\max}$ accounts for 24 to 41\% in Ammann--Beenker size ensembles of at least 24 tilings \cite{SM}.

\emph{Linear threshold and first fold.} These thresholds are eigenvalues of the problem linearized about the undeformed geometry, and the nonlinear equilibrium path determines the event they correspond to (Fig.~\ref{fig:scope}(c), Appendix~D). The 5/7 Pell approximant, which retains a mirror symmetry, bifurcates supercritically, whereas generic $E_2$ cuts have no exact mirror and deform smoothly without a bifurcation. Six random tilings of 1{,}393 vertices remain stable beyond their linear thresholds and first lose stability at a local fold, at \tNfoldLo--\tNfoldHi{} times the linear threshold of each tiling, after edge chord rotations reach 0.05~rad at \tNrotLo--\tNrotHi{} of it. Compared with the ordered frame of this size, the reduction is \tNpenLin\% for the linear thresholds and \tNpenFold\% between the fold and the ordered bifurcation. In the penalized ensembles the lower linear threshold is not matched by a lower first fold \cite{SM}.
At slenderness 0.03 the random tilings reach first-fiber strains of 0.9 to 2.1\% at their linear threshold, so elastic buckling precedes yield only in constituents with a higher yield strain \cite{SM}. The reduction by disorder weakens for stockier struts, and random icosahedral frames also localize (Appendix~E).

In summary, for a macroscopic transverse branch with an analytic tangent response, only the fourfold components of a uniform phason strain split the threshold at first order, and on the axial twofold path the phase average retains a sign-changing remainder of first-order size. At slenderness 0.03, random tilings lower the mean linear threshold to \abRatioLarge{} (Ammann--Beenker) and \penRatioLarge{} (Penrose) of the ordered value at the largest sizes, with the critical mode on the most compressed struts.

\begin{acknowledgments}The author acknowledges support from the Alexander von Humboldt Foundation through a Humboldt Research Fellowship.\end{acknowledgments}

\section*{Data Availability}The data that support the findings of this article are openly available at Zenodo (\url{https://doi.org/10.5281/zenodo.24090906}). The code is archived at the same record and on GitHub (\url{https://github.com/joohan-git/phason-frame-stability}).

\section*{Conflicts of Interest}The author declares no competing interests.

\section*{AI Use Disclosure}The computational scripts used in this study were developed with assistance from Claude Code (Anthropic) and Codex (OpenAI). All AI-assisted code was reviewed and tested by the author.

\bibliography{refs}

\clearpage
\begin{center}\textbf{END MATTER}\end{center}
\noindent\textit{Appendix A: Phason selection at a loaded instability.} The eightfold generator rotates physical space by $45^\circ$ and internal space by $135^\circ$. A phason strain $S$ maps physical to internal displacements and transforms as $S\mapsto R_\perp SR_\parallel^{-1}$. Writing $S=aI+bJ+cZ+dX$, with $J$ the quarter-turn, $Z=\mathrm{diag}(1,-1)$ and $X$ the symmetric off-diagonal unit matrix, the generator sends $(a,b,c,d)$ to $(-b,a,-c,-d)$ and a mirror sends it to $(a,-b,c,-d)$. Hence $(a,b)$ spans $E_2$, and $c$ and $d$ span $B_1$ and $B_2$. The phason amplitude is $|\delta|=\|S\|_F/\sqrt2$.

For $n=(\cos\phi,\sin\phi)$ and $m=(-\sin\phi,\cos\phi)$, the transverse strain $e=\tfrac12[-\sin(2\phi)Z+\cos(2\phi)X]$ is traceless. With $T_1=Z/\sqrt2$, $T_2=X/\sqrt2$ and $C_{\alpha\beta}=T_\alpha:C:T_\beta$, the contraction $e:C:e$ gives Eq.~(\ref{eq:cT}). The twofold elastic sector couples trace and traceless strains, so it drops out, and the hydrostatic geometric term is the same in every direction. The selection rule rests on a lemma that assumes an isotropic reference under hydrostatic stress, a simple transverse acoustic branch, an analytic tangent response and a branch that crosses zero with a nonzero pressure derivative. First-order perturbation evaluates the stiffness change on the unperturbed transverse polarization and gives Eq.~(\ref{eq:shift}). Equivariance permits a linear fourfold term only from $B_1\oplus B_2$ under $D_8$, or from the two $E_4$ copies under $D_{10}$. A twofold phason enters quadratically, because $\mathrm{Sym}^2(E_2)=A_1\oplus B_1\oplus B_2$ under $D_8$ and $A_1\oplus E_4$ under $D_{10}$. Cut tilings are not analytic in the phason strain, and equivariance then permits degree-one terms such as $z^2/|z|$ for a twofold phason $z$; a term of this form with a constant coefficient keeps its phase along a ray of fixed direction, so the sign reversal on $E_{2a}$ may reflect cell- and phase-dependent contributions. The full proof and the icosahedral case are given in the Supplemental Material \cite{SM}.

In eightfold frames the fourfold amplitude $|R_0(0)|$ of the zero-load elastic tensor grows linearly along $B_1$, while $|h_4|/|R_0(0)|$, with stiffness scaled so that the geometric term has unit pressure derivative, is 0.13 to 0.31 along the Pell path from 2/3 to 29/41. Both factors of Eq.~(\ref{eq:shift}) contribute. At 12/17 the fourfold amplitude of the loaded transverse stiffness at the threshold is 0.37 of $|R_0(0)|$, and the pressure derivative of the transverse stiffness is $-1.730$, of which $-0.730$ is internal softening and $-1$ the geometric term. Nonlinear bifurcation splittings agree with the linear ones within 2\% at 5/7 and 12/17 \cite{SM}.

The acoustic-root reconstruction of Fig.~\ref{fig:select}(c) uses the full loaded operator. For each cell, the pressure-dependent acoustic tensor gives a critical root in each direction, and a fit of these roots gives $|h_4|$. It does not use the first-order formula, which differs from the fitted amplitude by 28\% at $B_1$ 2/3 (41 vertices) and 5\% at $B_2$ 1/1 (24 vertices), and from 5/7 on by 0.008 to 0.09\% for $B_1$ and 0.01 to 0.18\% for $B_2$ \cite{SM}.

\smallskip\noindent\textit{Appendix B: Frame model and thresholds.} Every edge is a planar Euler--Bernoulli beam of unit length with rigid joints and a circular section of radius $r=0.03\ell$, so that $I/A=r^2/4$. A unit hydrostatic stress is imposed by solving the periodic cell for the three macroscopic strain components with full internal relaxation, including joint rotations and beam bending. The stability operator then uses only the resulting axial forces, on the undeformed geometry. The linear threshold $p_c$ is the smallest positive generalized eigenvalue of $Ku=pHu$, minimized over the sampled Bloch modes and the long-wave limit. Here $K$ is the reference elastic stiffness and $H$ is minus the consistent beam-column geometric stiffness of unit pressure \cite{mcguire_matrix_2000}, and rigid translations are removed at the zone center. Long-wave modes are evaluated in 8 or 12 directions, 24 for angular plots, and extrapolated to zero wavevector. Their instability is the loss of macroscopic rank-one convexity \cite{triantafyllidis_comparison_1993,geymonat_homogenization_1993}. Cell-scale modes are evaluated at the zone center and zone boundary. Two elements per edge are used for the phason paths, the Ammann--Beenker size ensembles and the penalized Ammann--Beenker ensembles of Fig.~\ref{fig:scope}(a). Four are used for the $E_2$ phase averages, the Penrose coefficient fits, the fitted and test tilings of Eq.~(\ref{eq:law}) and the Penrose size ensembles. Chain lengths are tested against fivefold-longer chains, up to 32{,}476 vertices for Ammann--Beenker and 4{,}414 for Penrose. Larger Ammann--Beenker tilings use the same stopping rule and larger Penrose tilings the same 3{,}000 and 4{,}500 sweeps, without this test \cite{SM}. Refinement from two to four elements lowers $c_0$ of \meshTwoFourN{} ordered cells by \meshTwoFourLo--\meshTwoFourHi\%. Adding the shear term of the corotational beam shifts the thresholds of \objNcells{} ordered and random test frames by at most $\objDp\times10^{-5}$ in relative terms, and $|h_4|$ of the ordered frames by at most \objDh\%. The exact square-lattice threshold of 0.5506 reproduces the published biaxial coefficient of rigid-jointed beams \cite{haghpanah_buckling_2014}. Independent frame solvers reproduce the thresholds of the smallest Pell cells within \xvalMax\%, and they reproduce the four phason paths and the Penrose selection and isotropic loss.

\smallskip\noindent\textit{Appendix C: Internal geometry and prediction.} Vertices are lifted to $\mathbb Z^4$ for Ammann--Beenker and $\mathbb Z^5$ for Penrose, then projected onto the orthogonal complement of the period plane. The local internal-height gradient $G_i$ at vertex $i$ is fitted within $R=4\ell$ by least squares, with weight $\exp(-2d_{ij}^2/R^2)$ for each neighbor $j$ at physical distance $d_{ij}$. The coordinate of Eq.~(\ref{eq:law}) is
\begin{equation}
 x=\max\Bigl[0,\;R\bigl(\max_i\|G_i\|_F-\max_i\|G_i^{(0)}\|_F\bigr)/\sigma_0\Bigr],
 \tag{C1}
\end{equation}
where the superscript $0$ denotes the ordered (canonical) tiling of the same period and $\sigma_0$ its root-mean-square internal-height spread. Equation~(\ref{eq:law}) is fitted to 84 Ammann--Beenker tilings and then evaluated, with $c$ fixed, on 24 Ammann--Beenker and 24 Penrose test tilings of other periods and another class, across disorder levels. A radius-two patch contains the vertices within two edge steps of a root, with their lifted edge directions. It is forbidden if it is absent from a quasicrystal reference atlas of 185 Ammann--Beenker and 184 Penrose types, which stays unchanged for reference patches of radius 35 to 110 edge lengths. Penalized tilings are sampled with the weight $\exp[-\beta N_f-\mu V(s-s^*)^2/2]$, where $N_f$ counts vertices with a forbidden patch, $V$ is the vertex number, $s$ the internal-space variance and $s^*$ the mean variance of unbiased random tilings of the same cell, matched within \pzMoneMax\%.

\smallskip\noindent\textit{Appendix D: Nonlinear events.} Equilibrium paths use a corotational planar beam, in which all beams meeting at a rigid joint share one rotational degree of freedom, with the symmetric macroscopic strain as a further unknown. True hydrostatic pressure acts as a conservative load. Pseudo-arclength continuation follows each path, and the inertia of the tangent detects loss of stability. A bifurcation creates a secondary equilibrium branch at a singular tangent, and a fold is a turning point of pressure along an equilibrium branch. The edge chord rotation is the rotation of the line joining the two ends of an edge. A second solver uses corotational Hermite beams with arc-length control. Both reproduce the exact elastica of a pinned column and the exact macroscopic threshold of the square lattice. They agree to $10^{-5}$ on the 5/7 Pell bifurcation and on the fold of one random tiling, at two and four elements per edge.

\newpage\noindent\textit{Appendix E: Slenderness and other symmetry classes.} The reduction by disorder weakens for stockier struts. For random tilings of 1{,}393 vertices the random-to-ordered ratio rises from \tSlendA{} at slenderness 0.015 to \tSlendD{} at 0.10 (Fig.~\ref{fig:scope}(d)), while the $B_1$ and $B_2$ splitting coefficients vary by at most \tSlendHfour\% of their smallest value. Over the same range the mean largest strut force $n_{\max}$ of these tilings decreases from 6.38 to 3.24, but $p_cn_{\max}$ remains between 2.21 and 2.36, so the weaker reduction follows a lower force concentration. The selection requires that the critical mode of the ordered frame be macroscopic. In a stretching-dominated twelvefold frame of squares, triangles and $30^\circ$ rhombi, the conformal phason pair transforms like the fourfold harmonic and may couple linearly, yet the computed splitting grows quadratically. Its long-wave threshold lies just below a cell-scale zone-center threshold, and the loaded shear stiffness stays within 12\% of its unloaded value up to 96\% of the threshold before it falls through a pole at the zone-center instability, so the long-wave mode is induced by that cell-scale mode and the condition of the rule is not met. The residue of the pole falls 15-fold between the two cells, close to the squared ratio of their conformal amplitudes, 13.9, as expected if the splitting enters through the squared coupling to the cell-scale mode \cite{SM}.
Icosahedral frames retain spherical harmonics of degree two and four and have no such rule, yet their random tilings, generated by flip chains of fixed length, localize as well, with mean thresholds 34--48\% below the ordered value at up to 10{,}336 vertices \cite{SM}.

\clearpage
\onecolumngrid
\setcounter{figure}{0}\setcounter{table}{0}\setcounter{equation}{0}\setcounter{section}{0}\setcounter{secnumdepth}{1}
\renewcommand{\thefigure}{S\arabic{figure}}\renewcommand{\thetable}{S\arabic{table}}
\renewcommand{\theequation}{S\arabic{equation}}\renewcommand{\thesection}{S\arabic{section}}
\begin{center}{\large\textbf{Supplemental Material for: \papertitle}}\\[4pt]Joohan Nam\\Technische Universit\"at Dresden, Dresden, Germany\end{center}
\section{Computational methods}\label{sec:methods}
\noindent\textbf{Tilings.} Periodic tilings are canonical cuts of $\mathbb Z^4$ by rational planes, built from the Ammann--Beenker edge star with the cut-and-project construction \cite{kramer_periodic_1984,baake_guide_2002,baake_guide_2016}. Pell approximants $p/q$, with $p/q\to1/\sqrt2$, approach the quasicrystal along a $B_1$ phason path, and further rational planes sample $B_2$ and $E_2$ paths; the numerator $p$ is unrelated to the pressure. The $B_1$ cells have periods $(q,p,0,-p)$ and $(0,p,q,p)$ in $\mathbb Z^4$, with 41, 239, 1{,}393 and 8{,}119 vertices at 2/3, 5/7, 12/17 and 29/41. The $E_{2a}$ cells have periods $(q,p,0,-p)$ and $(0,q,2p,q)$, with 58, 338, 1{,}970 and 11{,}482 vertices at the same labels, and 1{,}130 at 9/13. Cells on paths other than $B_1$ carry the label of the Pell cell of equal phason amplitude, and equal labels therefore do not imply equal vertex counts. Penrose tilings are cut from $\mathbb Z^5$ in the same way \cite{de_bruijn_algebraic_1981}. Random tilings at fixed period are generated by Monte Carlo of legal flips of three-tile hexagons on the torus \cite{destainville_flip_2002,baake_guide_2016}, which preserves the period and the mean slope.

\noindent\textbf{Frames.} Every edge is a two-dimensional Euler--Bernoulli beam \cite{mcguire_matrix_2000} of unit length, with rigid joints and a circular section of radius $r=0.03\ell$, so that $I/A=r^2/4$. Density, thickness scatter and yield estimates use an equivalent rectangular section of fixed width and the same $I/A$, for which a thickness multiplier $g$ scales $EA$ by $g$ and $EI$ by $g^3$ (Section~\ref{sec:design}). The slenderness is the strut radius over its length, $r/\ell$, so a smaller value is a more slender strut. The phason-response calculations use two elements per edge and the $E_2$ phase averages four (Section~\ref{sec:cusp}.2), the calculations for the exponential relation, Eq.~(\ref{eq:law}) of the main text, use four, and the size ensembles use two for Ammann--Beenker and four for Penrose. The penalized and unbiased Ammann--Beenker ensembles of Section~\ref{sec:intervention}, also shown in Fig.~\ref{fig:scope}(a) of the main text, use two, the nonlinear random-tiling paths four, and the penalized fold comparison of Section~\ref{sec:intervention}.5 two. Refinement from two to four elements lowers the angular mean $c_0$ of \meshTwoFourN{} ordered cells by \meshTwoFourLo--\meshTwoFourHi\%, and refinement of \meshTwoEightWord{} of them to eight elements lowers those by a further \meshFourEight\%, by \meshTwoEightLo--\meshTwoEightHi\% in all. Random tilings shift by 1.0--1.5\% from two to four elements and by a further 0.1\% at eight elements in the tiling refined that far, while the isotropic loss coefficient rises by about 15\% from two to four elements (Section~\ref{sec:robust}). The geometric stiffness uses the axial prestress with the consistent beam-column form. Adding the shear term of the corotational beam, which makes the planar operator exactly objective under rigid rotation, shifts the thresholds of \objNcells{} ordered and random test frames by at most $\objDp\times10^{-5}$ and the fourfold splitting by at most \objDh\%. Critical pressures are reported in units of $\pi^2EI/\ell^3$.

\noindent\textbf{Critical pressure.} The prestress is linear. The periodic cell is solved for each of the three macroscopic strain components with full internal relaxation, joint rotations and beam bending included, which gives the homogenized stiffness $C_3$. The macroscopic strain under unit hydrostatic stress solves $C_3e=-(1,1,0)$ in an orthonormal strain basis, and the axial forces of the corresponding relaxed state define the geometric stiffness. The stability operator uses only these axial forces, on the undeformed geometry, so the bending of the prestressed state enters only through the nonlinear paths of Section~\ref{sec:nonlinear}. At the zone center the eigenproblem contains the periodic nodal degrees of freedom with rigid translations removed, and the macroscopic strain is not a degree of freedom there; macroscopic modes are reached through the long-wave limit. The linear threshold $p_c$ is the smallest positive generalized eigenvalue of $Ku=pHu$, minimized over the sampled Bloch modes and long-wave limits, where $K$ is the reference elastic stiffness and $H$ is minus the geometric stiffness generated by unit pressure \cite{mcguire_matrix_2000,haghpanah_buckling_2014}. Rigid translations are removed at the zone center. Long-wave modes, whose instability is the loss of macroscopic rank-one convexity \cite{triantafyllidis_comparison_1993,geymonat_homogenization_1993}, are evaluated in 8 or 12 directions, 24 for the angular plots of Fig.~\ref{fig:polar} and 16 for the load states of Section~\ref{sec:design}. They are Richardson-extrapolated to zero wavevector from wavevectors $2\pi\Delta q/\ell$ with $\Delta q=0.002$ and 0.001, and 0.0005 as a third step where stated, and cell-scale modes are evaluated at the zone center and zone-boundary points of each cell. The survey of periodic tilings samples a $4\times4$ Bloch grid, $8\times8$ for cells of at most 12 vertices and $2\times2$ for the 5/7 and 12/17 cells, and twelve long-wave directions at a single small wavevector, without extrapolation, and in all seven tilings above the quasicrystal the long-wave mode is critical. The survey values exceed the extrapolated thresholds of the 1/1, 2/3, 5/7 and 12/17 Pell cells by \surveyBiasMin--\surveyBias\%. The comparison with the quasicrystal therefore counts only tilings that exceed it by more than twice the largest of these biases. At each wavevector $p_c=1/\mu_{\max}$, where $\mu_{\max}$ is the largest eigenvalue of $K^{-1}H$. It is computed with a dense generalized eigensolver for small systems and otherwise with a sparse LU factorization of $K$ and an Arnoldi iteration for the eigenvalues of largest real part \cite{virtanen_scipy_2020}, so the smallest positive $p_c$ is an extremal eigenvalue and needs no spectral shift.

\noindent\textbf{Ensembles and intervals.} Random tilings are the end states of long flip chains (Section~\ref{sec:dis}.4). At 12{,}537 and 32{,}476 vertices for Ammann--Beenker and at 1{,}686 and 4{,}414 for Penrose, chains five times longer leave the mean threshold unchanged, and ``equilibrated'' below refers to tilings up to these sizes. Larger ensembles use the same stopping rule without this check and are finite-chain samples. Because two-to-four refinement lowers random thresholds by 1.0--1.5\% and ordered ones by 0.37--0.52\%, the Penrose ratios at four elements lie about 0.003--0.005 below their two-element values, a fifth of the Ammann--Beenker--Penrose difference at the largest sizes. Ensemble means of the 12/17 random-to-ordered ratio at slenderness 0.03 under pressure range from 0.56 to 0.59 for ensembles of 6 to 40 tilings with different chain lengths and discretizations. Brackets give 95\% intervals of the mean from bootstrap resampling over tilings or pairs, with 2{,}000 to 10{,}000 resamples.

\noindent\textbf{Nonlinear paths.} Equilibrium paths use a corotational planar beam, in which all beams meeting at a rigid joint share one rotational degree of freedom, with joint rotations and symmetric macroscopic strain as unknowns, under true hydrostatic pressure as a conservative load. They are followed by pseudo-arclength continuation with the inertia of the tangent as the stability test. An independent implementation with corotational Hermite beams and arc-length control serves as a check, and both reproduce the exact elastica of a pinned column and the exact macroscopic threshold of the square lattice. A bifurcation creates a secondary equilibrium branch at a singular tangent, whereas a fold is a turning point of pressure along an equilibrium branch.

\noindent\textbf{Mode localization.} For nodal translations $u_i$ of a critical mode, with $w_i=|u_i|^2$, the participation ratio is $P=(\sum_iw_i)^2/(N_{\mathrm{FE}}\sum_iw_i^2)$. The sums run over all $N_{\mathrm{FE}}$ finite-element nodes, intermediate nodes included, and exclude rotations. The effective number of participating nodes is $N_{\mathrm{eff}}=N_{\mathrm{FE}}P$. The edge-energy participation of Section~\ref{sec:dis}.5 and the vertex weights of Section~\ref{sec:intervention}.3, which include rotations, are separate measures and are not compared with $P$.

\noindent\textbf{Angular harmonics.} The long-wave critical pressure $p_c(\phi)$ for transverse direction $\phi$ is fitted by least squares as $c_0+\mathrm{Re}[h_2e^{-2i\phi}]+\mathrm{Re}[h_4e^{-4i\phi}]$. Here $c_0$ is the angular mean, and the fourfold splitting is the amplitude $|h_4|$, so the fourth harmonic alone has a peak-to-peak range of $2|h_4|$. The isotropic loss is the deficit of $c_0$ below the quasicrystal value.

\noindent\textbf{Internal-space measures.} The phason amplitude $|\delta|$ is the Frobenius norm of the uniform phason strain $S$ divided by $\sqrt2$, which equals $(a^2+b^2+c^2+d^2)^{1/2}$ in the notation of Section~\ref{sec:rep}. For Penrose cells the same norm is taken over the phason strain of the $\mathbb Z^5$ lift. Vertices are lifted to $\mathbb Z^4$ for Ammann--Beenker and $\mathbb Z^5$ for Penrose, then projected onto the orthogonal complement of the period plane with an orthonormal basis, so internal heights and the variance are measured in units of the integer lattice. The window distance is the mean distance outside the canonical acceptance window, and the internal-space variance is the mean squared distance from the mean internal height. For Eq.~(\ref{eq:law}) of the main text, $G_i$ is the local internal-height gradient fitted within $R=4\ell$ by weighted least squares. Each squared residual carries the weight $\exp(-2d_{ij}^2/R^2)$, where $d_{ij}$ is the physical distance from vertex $i$ to its neighbor $j$, periodic images included. The phason-gradient excess is $x=\max[0,R(\max_i\|G_i\|_F-\max_i\|G_i^{(0)}\|_F)/\sigma_0]$, where the superscript $0$ denotes the canonical reference and $\sigma_0$ is its root-mean-square internal-height spread. A radius-two patch contains the vertices within two edge steps of a root and the edges between them, with their lifted edge directions, after periodic images are unwrapped. A patch is forbidden if it does not occur in a quasicrystal reference atlas, whose 185 Ammann--Beenker and 184 Penrose types stay unchanged across reference patches of radius 35 to 110 edge lengths. The forbidden-patch fraction is the fraction of roots whose patches are forbidden.

\noindent\textbf{Patch penalty.} Tilings with lowered patch content are generated by the flip Monte Carlo above with the weight $W=\exp[-\beta N_f-\mu V(s-s^*)^2/2]$, where $N_f$ counts the vertices with a forbidden patch, $V$ is the number of vertices, $s$ the internal-space variance and $s^*$ its target. Proposals keep the uniform vertex choice and legality test of the unbiased sampler, so Metropolis acceptance on $W$ satisfies detailed balance, which an enumeration of all \pzEdges{} directed edges of two complete flip components verifies (Section~\ref{sec:intervention}.6). The penalty uses $\beta=\pzBetaAb$ for Ammann--Beenker, \pzBetaPen{} for Penrose and $\mu=\pzKappa$, with $s^*$ the mean variance of \pzN{} unbiased random tilings of the same cell. The penalized ensembles are fixed-length penalized chains from the canonical tiling, \pzN{} per cell, with a variance mismatch of at most \pzMoneMax\%, and they are compared only with the unbiased tilings of the same cell. The periodic pairs of Section~\ref{sec:intervention}.4 are defined there.

\noindent\textbf{Verification.} The exact square-lattice threshold of 0.5506 (Section~\ref{sec:nonlinear}) reproduces the published biaxial value of $0.453\,E(t/\ell)^3$ for rigid-jointed beams, which is \haghpanahConv{} in the units used here \cite{haghpanah_buckling_2014}. An exact beam-column member stiffness reproduces the reference-lattice thresholds of Section~\ref{sec:design}.1 within 0.008\%, and a closed form gives the triangular rotation modes. An independent implementation of the frame model reproduces the Pell thresholds, with differences of \xvalMin\% and \xvalMax\% on the 1/1 and 2/3 cells. It also reproduces the four phason paths and the Penrose selection and isotropic loss. It further reproduces the ordered Ammann--Beenker thresholds of Table~\ref{tab:design-map}, the offset-mean $c_0$ of the test cells of Section~\ref{sec:dis}.3 to median absolute differences of $2\times10^{-5}$ and $3\times10^{-4}$, and the thresholds of the \pzXcRerunN{} disordered tilings and four periodic cells of Section~\ref{sec:intervention} within $\pzXcRerun$ and $\pzXcB$.

\section{Phason representations and the selection rule}\label{sec:rep}
\noindent\textbf{\thesection.1 Eightfold action.} The eightfold generator acts as a rotation by $45^\circ$ in physical space and by $135^\circ$ in internal space. A phason strain $S$ maps physical to internal displacements and transforms as $S\mapsto R_\perp SR_\parallel^{-1}$. Writing $S=aI+bJ+cZ+dX$ with $J$ the quarter-turn and $Z$, $X$ the two traceless symmetric matrices, the generator sends $(a,b,c,d)$ to $(-b,a,-c,-d)$, and a mirror sends it to $(a,-b,c,-d)$. The phason strains therefore decompose as $\repPhason$ under $D_8$, and a two-dimensional elastic tensor as $\repElastic$. The twofold and fourfold parts have the amplitudes $|\delta_2|=(a^2+b^2)^{1/2}$ and $|\delta_4|=(c^2+d^2)^{1/2}$.

\noindent\textbf{\thesection.2 Lemma.} Consider a two-dimensional isotropic reference under hydrostatic stress, with a simple transverse acoustic branch and an analytic tangent response. Its first-order transverse stiffness shift contains only the angular harmonics zero and four. If the branch crosses zero with nonzero pressure derivative, its critical-pressure shift has the same angular content, and a twofold perturbation can contribute only at second order.

\noindent\emph{Proof.} Let $n=(\cos\phi,\sin\phi)$ and $m=(-\sin\phi,\cos\phi)$, where $\phi$ is the direction angle. For an elastic tangent $C$ with the minor and major symmetries, the material contribution to the transverse acoustic stiffness is
\begin{equation}
 c_T=m_in_jC_{ijkl}m_kn_l=e:C:e,\qquad e=\tfrac12(m\otimes n+n\otimes m).
 \label{eq:contraction}
\end{equation}
With $Z=\mathrm{diag}(1,-1)$ and $X$ the symmetric off-diagonal unit matrix, $e=\tfrac12[-\sin(2\phi)Z+\cos(2\phi)X]$, which is traceless. Define $T_1=Z/\sqrt2$, $T_2=X/\sqrt2$ and $C_{\alpha\beta}=T_\alpha:C:T_\beta$. Then
\begin{equation}
 c_T(\phi)=\frac{C_{11}+C_{22}}4+\frac{C_{22}-C_{11}}4\cos4\phi-\frac{C_{12}}2\sin4\phi.
\end{equation}
The twofold elastic sector couples trace and traceless strains and therefore makes no contribution to this contraction, and the geometric contribution of a hydrostatic prestress is independent of direction. For a simple transverse eigenvalue, first-order perturbation theory evaluates the stiffness perturbation on the unperturbed transverse polarization. If the isotropic reference eigenvalue is $\tau_0(p)$ with $\tau_0(p_0)=0$, then
\begin{equation}
 \delta p_c(\phi)=-\frac{\delta\tau_T(\phi,p_0)}{\partial_p\tau_0(p_0)}.
\end{equation}
The denominator is nonzero and independent of direction, so the pressure shift retains only the zero and fourfold harmonics. Equivariance then permits linear fourfold coupling only from $B_1\oplus B_2$ under $D_8$, or from the two $E_4$ copies under $D_{10}$. A twofold phason can contribute quadratically, because $\mathrm{Sym}^2(E_2)=A_1\oplus B_1\oplus B_2$ under $D_8$ and $A_1\oplus E_4$ under $D_{10}$. $\blacksquare$ The lemma assumes an analytic tangent response. A cut tiling changes discontinuously with the phase of the cut, so its response need not be analytic in the phason strain. A single window offset breaks the point group, so equivariance constrains the average over the phason torus rather than a single cut. Without differentiability, equivariance permits degree-one fourfold terms such as $z^2/|z|$ for a twofold phason $z$, and the lemma bounds only the analytic part. A constant-coefficient term of this form has a fixed phase along an axial ray and cannot by itself produce the sign reversal observed below, which may reflect cell- and phase-dependent contributions. On the axial path the four-element data of Section~\ref{sec:cusp}.2 show a remainder of first-order size that changes sign, and its functional form remains open.

\noindent The lemma, which underlies the selection rule, describes the analytic tangent response, and the isotropic loss is measured separately. The lemma applies to the frames through their loaded tangent condensed onto the macroscopic displacement gradient. Under hydrostatic stress the geometric part, $-p\,\delta_{ik}n_jn_l$, is isotropic, and the condensed material part is a symmetric fourth-order tensor with minor symmetries when the operator is objective under rigid rotation. The planar operator used for the thresholds omits a small corotational shear term and is therefore objective only approximately; adding that term shifts the thresholds by at most $\objDp\times10^{-5}$ in relative terms and $|h_4|$ by at most \objDh\% (Section~\ref{sec:methods}), so the lemma applies to the computed $B_1$ and $B_2$ splittings within these bounds. For the cancelled $E_2$ phase averages the term is evaluated at four elements per edge on every torus tiling of the $E_{2a}$ cells 2/3, 5/7 and 12/17 and of the $E_{2\mathrm{diag}}$ cells 1/1, 2/3 and 5/7, and on 40 paired offsets at 29/41. It shifts the $E_{2a}$ averages by at most 0.6\% of their value, or $4\times10^{-5}$ of the $B_1$ splitting, and the much smaller $E_{2\mathrm{diag}}$ averages by at most 4.2\%.

\noindent\textbf{\thesection.3 Tenfold and icosahedral classes.} Under $D_{10}$ the Penrose phason strains decompose as $E_4\oplus E_4\oplus E_2$, and only the two $E_4$ copies map linearly to the fourfold splitting. For Penrose we write the in-plane internal displacement as $w=az+bz^*$ with $z=x+iy$ and the asterisk for complex conjugation, and the strain of the remaining internal coordinate as $v=S_{31}+iS_{32}$. The complex coordinates $a$ and $v$ belong to the two $E_4$ copies and $b$ to $E_2$. Throughout, $h_4$ follows the harmonic convention of Section~\ref{sec:methods}, with fourth-harmonic contribution $\mathrm{Re}[h_4e^{-4i\phi}]$, amplitude $|h_4|$ and peak-to-peak range $2|h_4|$. To first order $h_4=\kappa_aa^*+\kappa_vv^*$, where $\kappa_a$ and $\kappa_v$ are linear coupling coefficients. Under the icosahedral group the phason strains decompose as $G_g\oplus H_g$ and the elastic tensor as $2A_g\oplus G_g\oplus 3H_g$. The transverse contraction there retains the $l=2$ and $l=4$ parts, which contain $H_g$ and $G_g\oplus H_g$, so both $G_g$ and $H_g$ can split the threshold at first order and the planar selection rule has no three-dimensional counterpart.

\noindent\textbf{\thesection.4 No isotropic invariant.} No phason strain component is invariant under $D_8$ or $D_{10}$. An isotropic term linear in the phason amplitude therefore cannot arise from an analytic expansion of the tangent stiffness.

\section{Critical pressure near the quasicrystal}\label{sec:cusp}
\noindent\textbf{\thesection.1 Pell sequence.} The approximants from 1/1, a cell of 7 vertices, to 29/41 lie on a $B_1$ path, with phason amplitude from \cuspDeltaMax{} to $\cuspDeltaMin$. The fourfold splitting $|h_4|$ needs no limiting value and is the primary observable. The limit is estimated at two elements per edge in three ways. The eight-direction angular mean of the 29/41 cell gives 0.799833. The angular midpoint, the mean of the thresholds at $0^\circ$ and $45^\circ$, gives 0.799832 for a 70/99 cell of 47{,}321 vertices and 0.799831--0.799834 for the 29/41 cell under small-wavevector Richardson extrapolation with two wavevector pairs. The minima of the four phason families, up to 0.799821 over the 200 $E_{2a}$ offsets at 29/41, and the minimum of the 70/99 cell, 0.799823, lie below all three. All estimates round to \pcQC. The isotropic losses of Fig.~\ref{fig:isoscan} and Table~\ref{tab:pz-pairs} use the reference 0.79984, the midpoint of a sensitivity interval [0.79981, 0.79987] that contains these estimates, and the bars of Fig.~\ref{fig:isoscan}(b) span this interval. With the 29/41 mean as reference instead, the Pell coefficients of the isotropic loss become 0.04--0.07 rather than 0.05--0.08. A log--log fit along $B_1$ gives an exponent of \hFourAlphaBone, and $|h_4|/|\delta|$ stays between \hFourOverDeltaMin{} and \hFourOverDeltaMax{} down to $|\delta|=\cuspDeltaMin$. Each $B_1$ cell has four tilings on its phason torus, all with the same $h_4$ to $10^{-9}$, so the window offset does not cause this spread. Divided by the signed $B_1$ strain component $(S_{xx}-S_{yy})/2$, the coefficient is $-0.34$, $-0.19$, $-0.45$, $-0.32$ and $-0.38$ for the Pell cells 1/1, 2/3, 5/7, 12/17 and 29/41, and $-0.36$ for the 9/13 cell, which lies on the $B_1$ path outside the Pell sequence. Its sign is the same in every cell, as a linear response requires, and its magnitude varies between 0.19 and 0.45 without a trend. For the total deficit $p_{\mathrm{QC}}-p_{c,\min}$ of the directional minimum $p_{c,\min}$ below the limiting pressure $p_{\mathrm{QC}}$, a fit over six $B_1$ cells with $|\delta|$ from \cuspDeltaMax{} to $\cuspDeltaMin$ gives an exponent of \alphaInd{} with a 95\% interval of \alphaLo--\alphaHi. This interval assumes the limiting pressure \pcQC{} and a log-residual error model.

\begin{figure}[tbp]\centering
\includegraphics[width=\textwidth]{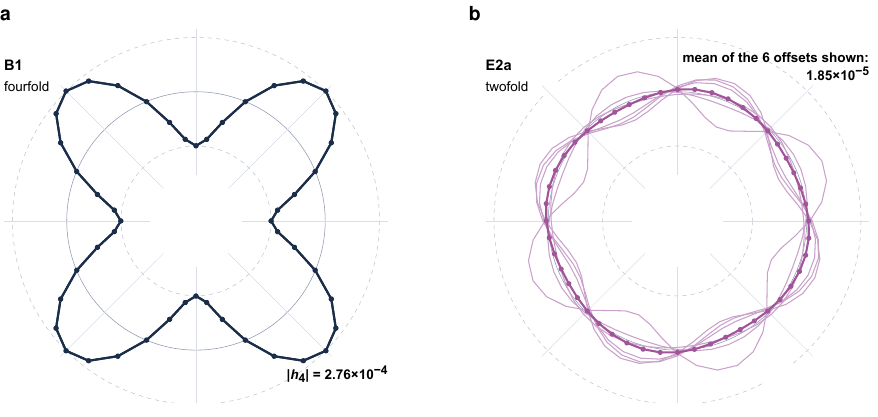}
\caption{\textbf{Directional critical pressures at matched phason amplitude.} (a) A 12/17 $B_1$ approximant. (b) 12/17 $E_{2a}$ approximants, where $E_{2a}$ is the $E_2$ path along the octagonal axis. The radial offset from the solid ring is $p_c(\phi)-c_0$, where $c_0$ is the angular mean, magnified equally in both plots, with dashed rings at $\pm2.76\times10^{-4}$. The matched amplitude is $|\delta|=8.67\times10^{-4}$. Dots mark 48 sampled directions, 24 computed with period $\pi$. Thin $E_{2a}$ curves show six window offsets, with $|h_4|\le1.41\times10^{-4}$ each, and the thick curve is their mean. The curves use two elements per edge; the exact phase average at 12/17 is $-0.006$ of the $B_1$ splitting at four elements (Table~\ref{tab:e2avg}). The angle $\phi$ increases counterclockwise from the horizontal axis.}\label{fig:polar}
\end{figure}

\noindent\textbf{\thesection.2 Other paths and phase averaging.} Along $B_2$ the fourfold splitting coefficient $|h_4|/|\delta|$ is \hFourOverDeltaBtwoMin--\hFourOverDeltaBtwoMax{} over four sizes, and a log--log fit gives an exponent of \hFourAlphaBtwo; the total splitting coefficient $(c_0-p_{c,\min})/|\delta|$ of three further $B_2$ cells with amplitudes of 0.07--0.20 is \kappaBtwoMin--\kappaBtwoMax. Along the $E_2$ path through the octagonal axis, $E_{2a}$, a single rational cut carries a fourfold splitting whose sign depends on the phase of the cut. At 12/17 individual cuts retain up to 0.65 of the $B_1$ splitting over all 437 tilings on the phason torus (Fig.~\ref{fig:polar} shows six). The average over the phase of the cut measures the response of the family of cuts (Table~\ref{tab:e2avg}). For a rational cell the tilings are parametrized by the window offset on the phason torus $\mathbb R^2/\Gamma$, with $\Gamma$ the internal-space projection of $\mathbb Z^4$. The uniform measure on this torus is the phase average. The tiling changes only where the offset crosses a translate of the window boundary, so the torus splits into polygons of constant tiling. We enumerate these polygons exactly up to 12/17, with 17 to 437 distinct tilings for 2/3 to 12/17, and weight each tiling by its area; the weights sum to one. An independent Monte Carlo over $1.5\times10^5$ to $10^6$ uniform offsets reproduces the weights and the averages. At 29/41, with 11{,}482 vertices, we average over 200 uniform offsets. The settings are $r/\ell=0.03$ and eight directions, with three small-wavevector steps whose last removes the residual quartic error of the Richardson extrapolation. A mirror of the cut maps each tiling to one of equal weight with complex-conjugate $h_4$, so $\langle h_4\rangle$ is real. Two elements per edge, the setting of the single-cut calculations, carry a discretization error that acts like a linear $E_2$ coupling. Refining to four elements shifts $\mathrm{Re}\,h_4$ of every cut by nearly the same amount: $-9.7\times10^{-6}$ at 12/17, with a spread of 8\% of the shift over the 219 inversion classes of the torus, and $-1.79\times10^{-6}$ at 29/41, over 40 paired offsets with a correlation of 0.9996. These are $-0.011|\delta|$ and $-0.012|\delta|$, whereas $B_1$ changes by less than 0.5\% in these cells and by at most 0.51\% at 2/3. Eight elements change the exact $E_{2a}$ averages relative to four by 0.0003, 0.0010 and 0.0021 of the $B_1$ splitting at 2/3, 5/7 and 12/17, about a sixteenth of the two-to-four shift, as for the angular mean $c_0$ (Section~\ref{sec:methods}). The values below therefore use four elements per edge, with the $B_1$ splitting at the same discretization. The exact average is 0.30, 0.10, 0.11 and $-0.006$ of the $B_1$ splitting at matched amplitude for 2/3, 9/13, 5/7 and 12/17 (Table~\ref{tab:e2avg}). At 29/41 the 200-offset two-element mean plus the paired four-element shift gives $-0.072\pm0.004$, resolved from zero and of the sign reached at 12/17. The raw two-element sample mean has an imaginary part 2.4 standard errors from zero; the real part is the mirror-symmetric estimator. The single-cut values at 29/41 are mostly imaginary, with standard deviations of $2.84\times10^{-6}$ for the real and $1.56\times10^{-5}$ for the imaginary part, so the real mean is determined about 5.5 times more precisely than the imaginary one, whose expectation is zero. The 200 offsets are consistent with a uniform distribution on the torus, with Kolmogorov--Smirnov statistics of 0.061 and 0.072, below the 5\% critical value of 0.096. Per unit amplitude, $\mathrm{Re}\langle h_4\rangle/|\delta|$ is 0.056, 0.037 and 0.050 at 2/3, 9/13 and 5/7, and $-0.002$ and $-0.027$ at the two smallest amplitudes. At 12/17 the average is a small difference of per-tiling values with a weighted spread of $9.4\times10^{-5}$. The average is of first order from 2/3 to 5/7, with a two-point exponent of 1.1, changes sign between 5/7 and 12/17, and at 29/41 is $-0.072$ of the $B_1$ splitting. No single power law describes it, and no quadratic regime appears in the computed range. Amplitude and period vary together along the Pell-labelled cells. The 9/13 cell, with 1{,}130 vertices at $|\delta|=0.011$, has more vertices than 5/7 at a larger amplitude and gives 0.037 per unit amplitude, against 0.056 and 0.050 at 2/3 and 5/7. At two elements the same cells give 0.30, 0.12, 0.13, 0.029 and $-0.040$, so the sign change appears one cell later and the 5/7 to 12/17 secant mimics a quadratic decay. The same exact averaging applies to $B_2$ and to the second $E_2$ family, $E_{2\mathrm{diag}}$ along the diagonal, which shares the $B_2$ amplitudes. Their tori hold 21, 137 and 813 ($B_2$) and 31, 195 and 1{,}151 ($E_{2\mathrm{diag}}$) distinct tilings at 1/1, 2/3 and 5/7, and 12/17 uses 200 uniform offsets. For $B_2$, $|\langle h_4\rangle|/|\delta|$ is 0.436, 0.425, 0.468 and 0.493, within 0.5\% of the mean single-cut value $\langle|h_4|\rangle/|\delta|$. At four elements per edge the $B_2$ values at 1/1, 2/3 and 5/7 are 0.427, 0.419 and 0.463, within 2\% of the two-element ones. For $E_{2\mathrm{diag}}$, single cuts give $\langle|h_4|\rangle/|\delta|$ of 0.112, 0.101, 0.090 and 0.092, whereas the phase average $|\langle h_4\rangle|/|\delta|$ at four elements gives 0.0038, 0.0018 and $3.5\times10^{-4}$ at 1/1, 2/3 and 5/7 (0.0042, 0.0019 and $1.5\times10^{-4}$ at two elements), and 200 offsets give $0.003\pm0.008$ at 12/17 at two elements. Between 1/1, 2/3 and 5/7 the four-element average $|\langle h_4\rangle|$ falls with local exponents of 1.4 and 1.9 in the amplitude, and at 12/17 it is not resolved from zero.

\begin{table}[tbp]\centering
\caption{Phase-averaged fourfold splitting on the $E_{2a}$ path. $\mathrm{Re}\langle h_4\rangle$ is the mean over the phason torus, real by the mirror symmetry, in units of $\pi^2EI/\ell^3$, exact up to 12/17 at four elements per edge, and at 29/41 the 200-offset two-element mean corrected by the paired four-element shift of 40 offsets, with its standard error; the last column gives the two-element ratio. The ratio divides by the $B_1$ splitting at matched amplitude. Tilings counts distinct tilings on the torus, or offsets at 29/41. Rows are ordered by decreasing amplitude, and each cell carries the label of the $B_1$ Pell cell of equal amplitude (Section~\ref{sec:methods}).}\label{tab:e2avg}
\begin{tabular}{lcccccc}\hline
Cell & Vertices & $|\delta|$ & Tilings & $\mathrm{Re}\langle h_4\rangle$ & $\mathrm{Re}\langle h_4\rangle/|h_4|_{B_1}$ & Two elements \\\hline
2/3 & 58 & $0.029$ & 17 & $1.64\times10^{-3}$ & $0.299$ & $0.304$ \\
9/13 & 1{,}130 & $0.011$ & 256 & $3.92\times10^{-4}$ & $0.102$ & $0.116$ \\
5/7 & 338 & $0.0051$ & 82 & $2.54\times10^{-4}$ & $0.111$ & $0.127$ \\
12/17 & 1{,}970 & $0.00087$ & 437 & $-1.64\times10^{-6}$ & $-0.006$ & $0.029$ \\
29/41 & 11{,}482 & $0.00015$ & 200 & $(-4.03\pm0.20)\times10^{-6}$ & $-0.072\pm0.004$ & $-0.040$ \\
\hline\end{tabular}
\end{table}

\noindent\textbf{\thesection.3 Penrose.} Matched Penrose cells with equal $E_4$ amplitude and $E_2$ amplitudes differing by a factor of 18 give fourfold splittings that agree within the offset scatter, except at the largest $E_2$ amplitude, where the quadratic $E_2$ term is visible. At four elements per edge, a joint fit over nine cells gives an $E_2$ to $E_4$ coefficient ratio of \penEtwoRatio, and an independent construction gives a ratio consistent with zero, $-0.020$ with a 95\% phase-bootstrap interval of $-0.086$ to 0.050. At equal $|a|$ the averages of the two lines differ by 0.08 to $0.25\times10^{-3}$, within the offset standard deviations of 0.27 to $1.05\times10^{-3}$ of the larger-$E_2$ cells (Table~\ref{tab:penrose}). Fig.~\ref{fig:select}(b) of the main text also shows the two smallest cells of each line, of 22 to 94 vertices, which the fit excludes; the exception there is the 36-vertex cell with $|b|=0.118$, whose splitting is 2.4 times that of the $a$-line cell of equal $|a|$. The points of Fig.~\ref{fig:select}(b) of the main text are two-element averages. The joint fit minimizes $\sum_j[(\mathrm{Re}\langle h_4\rangle_j-\kappa_aa_j-\kappa_bb_j-\nu b_j^2)/|a_j|]^2$ over the nine cells of Table~\ref{tab:penrose}, where $a$ and $b$ are the $E_4$ and $E_2$ components of the in-plane internal pair. The second $E_4$ copy, carried by the remaining internal coordinate, vanishes in every cell of these two fits ($|v|<3\times10^{-17}$), so the $E_4$ amplitude of Fig.~\ref{fig:select}(b) of the main text is $|a|$. Separate cells with nonzero $v$, one offset each, do not fix its coupling coefficient. The fit gives $\kappa_a=-0.444$, $\kappa_b=-0.0081$ and $\nu=-0.43$, so the ratio $\kappa(E_2)/\kappa(E_4)$ of Fig.~\ref{fig:select}(b) of the main text is $\kappa_b/\kappa_a=0.018$. At two elements per edge the same fits give $\kappa_a=-0.445$, $\kappa_b=-0.0085$, $\nu=-0.72$ and an independent ratio of $-0.019$ with an interval of $-0.086$ to 0.051. The independent construction fits the same model to six cells of 94 to 2{,}728 vertices with 24 window offsets each, and its interval comes from 5{,}000 phase-bootstrap draws.

\begin{table}[tbp]\centering
\caption{Penrose cells of the joint fit. The $a$-line has equal $E_2$ to $E_4$ ratio and the $b$-line an 18 times larger $E_2$ amplitude at the same $|a|$. $\mathrm{Re}\langle h_4\rangle$ is the mean over the offsets at four elements per edge and SD its standard deviation across offsets, both in units of $10^{-3}\pi^2EI/\ell^3$.}\label{tab:penrose}
\begin{tabular}{lcccccc}\hline
Cell & Vertices & $|a|$ & $|b|$ & Offsets & $\mathrm{Re}\langle h_4\rangle$ & SD \\\hline
$a$, order 2 & 152 & 0.0279 & 0.00658 & 5 & $9.802$ & 1.612 \\
$a$, order 3 & 398 & 0.0106 & 0.00251 & 5 & $-4.433$ & 0.925 \\
$a$, order 4 & 1{,}042 & 0.00407 & 0.000960 & 8 & $1.915$ & 0.408 \\
$a$, order 5 & 2{,}728 & 0.00155 & 0.000367 & 5 & $-0.832$ & 0.125 \\
$a$, order 6 & 7{,}142 & 0.000593 & 0.000140 & 5 & $0.259$ & 0.038 \\
$b$, order 3 & 246 & 0.00407 & 0.0172 & 5 & $2.165$ & 1.052 \\
$b$, order 4 & 644 & 0.00155 & 0.00658 & 5 & $-1.019$ & 0.362 \\
$b$, order 5 & 1{,}686 & 0.000593 & 0.00251 & 8 & $0.181$ & 0.271 \\
$b$, order 6 & 4{,}414 & 0.000227 & 0.000960 & 5 & $-0.090$ & 0.190 \\
\hline\end{tabular}
\end{table} The Penrose reference 0.8106 of Fig.~\ref{fig:isoscan} lies just above the angular mean 0.81056 of the largest $a$-line cell, of 7{,}142 vertices.

\noindent\textbf{\thesection.4 Convergence.} Mesh settings and the tested refinement shift are given in Section~\ref{sec:methods}. The ordered references in Fig.~\ref{fig:isoscan} correspond to its two-element discretization.

\begin{figure}[tbp]\centering
\includegraphics[width=0.66\textwidth]{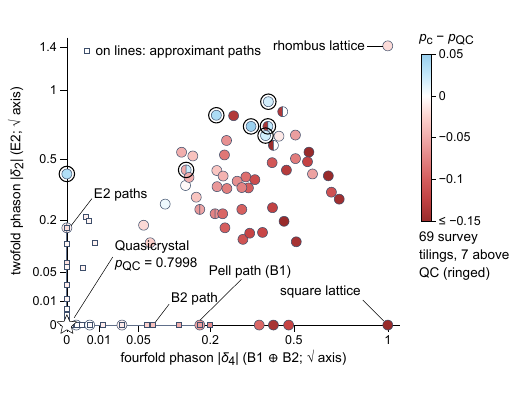}
\caption{\textbf{Slope-space survey of periodic tilings.} A two-dimensional projection of slope space, with \nSlopesUniq{} distinct survey tilings colored by their pressure difference from the quasicrystal. The axes are the twofold and fourfold phason amplitudes $|\delta_2|$ and $|\delta_4|$ of Section~\ref{sec:rep}.1. Rings mark the \nAboveQC{} tilings exceeding the quasicrystal by more than twice the largest survey bias measured in four Pell cells. Separate symbols and lines show the $B_1$, $B_2$ and $E_2$ approximant paths, whose approximants are not counted among the survey tilings. Split symbols mark tilings at the same projected position with different critical pressures.}\label{fig:survey}
\end{figure}

\noindent\textbf{\thesection.5 Survey of periodic tilings.} The survey fixes the Ammann--Beenker edge star, the projections of the four basis vectors of $\mathbb Z^4$ at $0^\circ$, $45^\circ$, $90^\circ$ and $135^\circ$. Planes spanned by two integer lattice vectors then generate canonical periodic cuts of unit squares and $45^\circ$ rhombi. Their Pl\"ucker coordinates give the six tile counts per period cell \cite{bedaride_no_2015}. The admissible slopes lie in the totally nonnegative Grassmannian $\mathrm{Gr}_{\ge0}(2,4)$, with periodic cuts at its rational points, and the quasicrystalline slope is its unique eightfold point. Tilting the cut away from that slope gives a uniform phason strain. Across \nSlopesUniq{} distinct periodic tilings the critical pressure ranges from \pcSquare{} for the square lattice (0.5506 exact, Section~\ref{sec:nonlinear}) to \pcPeriodicMax{} in units of $\pi^2EI/\ell^3$, the Euler load of one edge per unit edge length (Fig.~\ref{fig:survey}). Within this range, Pell approximants $p/q$ of the quasicrystal, such as 5/7, 12/17 and 29/41, approach the limiting pressure \pcQC{} from below. By contrast, \nAboveQC{} periodic tilings have sampled thresholds \aboveQCmin--\aboveQCmax\% above the estimated quasicrystal value. This excess is more than twice the largest survey bias, \surveyBias\%, measured in four Pell cells (Section~\ref{sec:methods}). A direct refinement of these seven cells uses continuous minimization over the long-wave direction, three-step small-wavevector extrapolation and a $16\times16$ Bloch grid. It gives thresholds 1.6--6.0\% above $p_{\mathrm{QC}}$, all long-wave minima. The largest change from the survey value, 0.93\% at $(2,2,0,0)$, $(-1,2,2,0)$, is twice the Pell-based bias, so that bias is not a bound for every slope, although all seven remain above the quasicrystal.
The comparison is at fixed strut size. All seven are rich in rhombi, with 12.5--33\% squares against 41\% in the quasicrystal, so they carry 2.9--11.4\% more strut length per unit area, $\bar\ell=2(N_s+N_r)/(N_s+N_r/\sqrt2)$ for $N_s$ squares and $N_r$ rhombi. At equal relative density, with the strength coefficient $B=\pi^2p_c/(12\bar\ell^3)$ of Section~\ref{sec:design}, none of the seven exceeds the quasicrystal (Table~\ref{tab:above}), whereas square-rich tilings do: the square lattice by 21\%, and three tilings with 50--64\% squares by 1.8--4.5\%. Hence the quasicrystal does not maximize the threshold among the tilings of its tiles in either normalization, and the following sections concern the response of its threshold to phason strain.

\begin{table}[tbp]\centering
\caption{Periodic tilings whose sampled threshold exceeds the quasicrystal. Periods in $\mathbb Z^4$, tile counts per cell, areal strut length $\bar\ell$, refined threshold $p_c$ and strength coefficient $B$ against the quasicrystal values 2.414 and 0.04675.}\label{tab:above}
\begin{tabular}{lccccc}\hline
Periods & $N_s$, $N_r$ & $\bar\ell$ & $p_c$ & $B$ & $B/B_{\mathrm{QC}}-1$ (\%) \\\hline
$(1,0,3,1)$, $(-1,0,-1,3)$ & 2, 14 & 2.689 & 0.815 & 0.0345 & $-26.3$ \\
$(3,0,3,2)$, $(0,0,1,2)$ & 3, 10 & 2.582 & 0.848 & 0.0405 & $-13.3$ \\
$(2,0,2,2)$, $(1,0,2,3)$ & 2, 6 & 2.563 & 0.820 & 0.0400 & $-14.3$ \\
$(2,2,0,0)$, $(-1,2,2,0)$ & 4, 10 & 2.529 & 0.812 & 0.0413 & $-11.6$ \\
$(1,3,0,0)$, $(-1,2,2,0)$ & 2, 11 & 2.659 & 0.836 & 0.0366 & $-21.8$ \\
$(3,3,0,0)$, $(-1,2,1,2)$ & 9, 18 & 2.485 & 0.817 & 0.0438 & $-6.4$ \\
$(1,1,1,-1)$, $(0,0,1,1)$ & 2, 4 & 2.485 & 0.828 & 0.0443 & $-5.1$ \\
\hline\end{tabular}
\end{table}

\section{Disorder and its prediction}\label{sec:dis}
\begin{figure}[tbp]\centering
\includegraphics[width=0.72\textwidth]{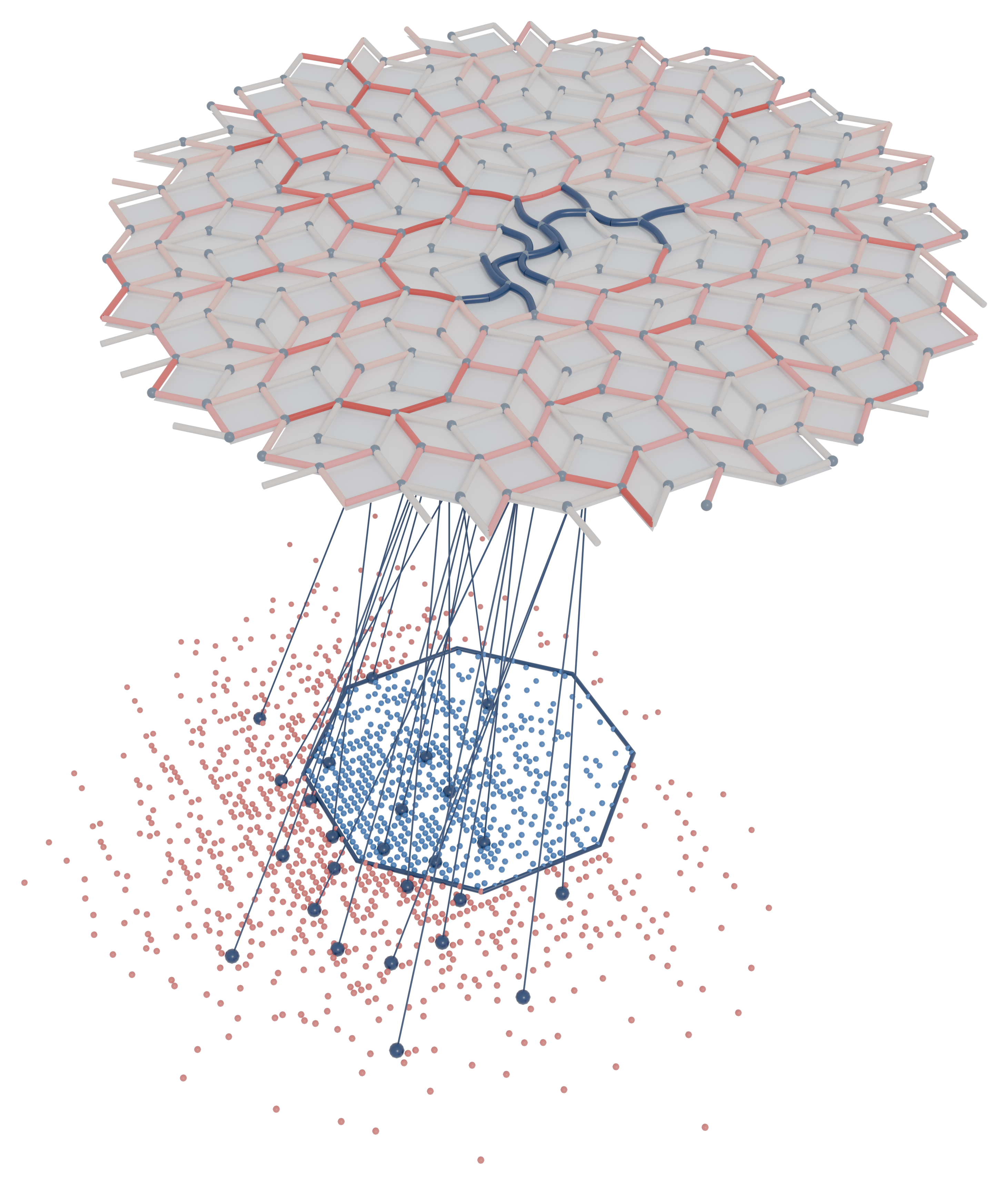}
\caption{\textbf{Physical and internal space of one random tiling.} Perspective rendering of the planar random 12/17 frame of Fig.~\ref{fig:gradfield} at slenderness 0.03 and of its internal-space lift, within eight edge lengths of the critical-mode maximum, including periodic images. The two spaces are displayed at independent scales. Top, the frame in physical space, with struts colored by axial compression and the critical mode in dark blue, at arbitrary amplitude and with struts thickened for display. Bottom, the internal-space positions of all its vertices, blue inside the acceptance window and red outside it. Threads join the 25 vertices of the mode core to their internal positions.}\label{fig:hero}
\end{figure}

\noindent\textbf{\thesection.1 Window distance.} Across \nWindowInd{} disordered 12/17 configurations at four elements per edge, from global accepted-flip, disk-restricted and biased planted-patch protocols, the mean distance outside the window ranks the critical pressure, the minimum over sampled wavevectors, with a rank correlation $r_{\mathrm{s}}=\rhoWindowInd$. The internal-space variance gives the same correlation to two decimal places. Figure~\ref{fig:hero} shows one random tiling as a frame above its internal-space lifts, with threads joining the vertices of its critical mode to their positions inside or outside the window.

\begin{figure}[tbp]\centering
\includegraphics[width=0.5\textwidth]{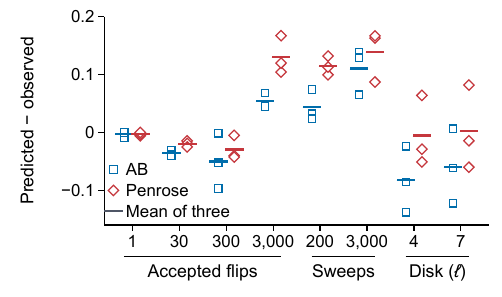}
\caption{\textbf{Residuals of the exponential relation by protocol.} Predicted minus observed $p_c/p_0$ of the 24 Ammann--Beenker and 24 Penrose test tilings by disorder protocol: accepted flips, sweeps, and flips confined to disks of radius 4 and 7 edge lengths at 3{,}000 sweeps. Bars mark means of three tilings.}\label{fig:residual}
\end{figure}

\noindent\textbf{\thesection.2 Transfer to test tilings.} Internal-space geometry tracks how far the mean pressure falls across disorder levels. The exponential relation $p_c/p_0=\exp(-cx)$, Eq.~(\ref{eq:law}) of the main text, relates the critical pressure $p_c$ of a tiling to the pressure $p_0$ of the ordered (canonical) tiling at the same period and discretization through the phason-gradient excess $x$ of Section~\ref{sec:methods}. Fitted on 84 Ammann--Beenker tilings, it gives $c=\tTwoC$ and is applied unchanged to 24 Ammann--Beenker and 24 Penrose test tilings that are not used in the fit and span disorder levels (Fig.~\ref{fig:scope}(a) of the main text). On these it gives $R^2=\tTwoRsqAB$ for Ammann--Beenker and $R^2=\tTwoRsqPen$ for Penrose, and $R^2=\tTwoRsqPooled$ overall with a mean absolute error of \tTwoMAE. The largest deviation, $0.167p_0$, occurs for a Penrose tiling after 3{,}000 accepted flips, and the largest deviation among the sweep cases is nearly equal. Across the means of three-tiling sets the relation overestimates random tilings by \tTwoBiasLo--\tTwoBiasHi{} of $p_0$. It thus tracks pressure differences across disorder levels, and it does not describe sample-to-sample variations within ensembles of random tilings. The radius $R=4\ell$ and 18 candidate forms of the coordinate and exponent are chosen before the fit. The form with $c=\tTwoC$ is selected on the fitted tilings alone, by cross-validation over groups of tilings, and the test tilings are generated afterwards. The fit uses Ammann--Beenker 12/17 cells, and the test tilings are 17/24 cells of 2{,}786 vertices and Penrose cells of 4{,}414 vertices with a separate phase, whose periods and starting configurations differ from those of the fit. The 84 fitted tilings combine four protocols. Accepted-flip runs of 10 to 3{,}000 flips give four tilings at each of six levels, and further runs of 1 to 1{,}000 flips six at each of four levels. Sweep runs of 20 to 3{,}000 sweeps, where a sweep is one flip attempt per vertex, give six at each of four levels, and flips confined to disks of radius 3, 5 and 7 edge lengths four each. At a fixed disorder level the relation has little predictive value. For the 12 test tilings with 1 to 3{,}000 accepted flips, which span four disorder levels, $R^2$ is 0.88 for Ammann--Beenker and 0.73 for Penrose. For the six tilings of the sweep protocol, at the end of long flip chains, it is $-3.0$ and $-27.5$, with mean absolute errors of 0.077 and 0.127 of $p_0$. For the six tilings flipped inside a disk of radius 4 or 7 edge lengths, it is $-0.75$ and 0.44. The pooled values therefore measure the separation of disorder levels, not the prediction of individual tilings (Fig.~\ref{fig:residual}).

Other coordinates of the disorder, inserted in the same one-parameter form and fitted on the same 84 tilings, give the test $R^2$ of Table~\ref{tab:baselines}. Lift-only measures of the amount of disorder, such as the internal-space variance excess, the window distances and the fraction of displaced vertices, transfer less well to Penrose tilings, whereas a symmetry-resolved variant of the gradient coordinate performs comparably to $x$. Paired bootstrap differences from $x$ include zero for the variance excess, the fraction of displaced vertices and the symmetry-resolved variant. Since the rank correlations of all these coordinates with the pressure lie between 0.79 and 0.96 in magnitude, ranking alone does not single out $x$.

\begin{table}[tbp]\centering
\caption{Test $R^2$ of $p_c/p_0=\exp(-cf)$ for coordinates $f$ of the disorder, with $c$ fitted on the same 84 Ammann--Beenker tilings and applied to 24 Ammann--Beenker and 24 Penrose test tilings. Displaced vertices are those whose lifts leave the acceptance window, at distances $d_i$, and $\sigma_0$ is the root-mean-square internal-height spread of the ordered tiling. The variance excess is $\max[0,(\mathrm{var}\,h/\mathrm{var}\,h^{(0)})^{1/2}-1]$, and the window distances are the maximum and the mean of $d_i/\sigma_0$. The largest displaced cluster, a connected set $C$ of displaced vertices, enters as $(|C|A/N)^{1/2}/R$, with $A$ the cell area, $N$ the vertex number and $R=4\ell$. The symmetry-resolved variant is the largest value over such clusters of $[\langle d_i\rangle_C/\sigma_0+\max(0,\max_C Rg_{4,i}/\sigma_0-\max^{(0)}Rg_{4,i}/\sigma_0)][1-\exp(-(|C|A/N)^{1/2}/R)]$, where $g_4$ is the norm of the symmetry-allowed fourfold part of the local phason gradient, $B_1\oplus B_2$ or the two $E_4$ copies.}\label{tab:baselines}
\begin{tabular}{lccc}\hline
Coordinate $f$ & Ammann--Beenker & Penrose & Pooled \\\hline
Phason-gradient excess $x$ & \tTwoRsqAB & \tTwoRsqPen & \tTwoRsqPooled \\
Symmetry-resolved gradient cluster & 0.85 & 0.85 & 0.85 \\
Internal-space variance excess & 0.84 & 0.63 & 0.73 \\
Maximum window distance & 0.82 & 0.70 & 0.76 \\
Fraction of displaced vertices & 0.78 & 0.69 & 0.73 \\
Largest displaced cluster & 0.70 & 0.57 & 0.64 \\
Forbidden-patch fraction & 0.58 & 0.39 & 0.48 \\
Mean window distance & 0.53 & 0.34 & 0.43 \\
$\ln(1+\text{flips per vertex})$ & 0.51 & 0.60 & 0.56 \\
Flips per vertex & $-0.02$ & $-0.12$ & $-0.07$ \\
\hline\end{tabular}
\end{table}

The transfer to Penrose tilings does not rely on $x$ alone. A second measure, the fraction of radius-two patches absent from the quasicrystal, ranks the pressure deficit of 48 Ammann--Beenker cells, periodic approximants and few-flip, equilibrated and disk-cluster tilings of 268 to 483 vertices at two elements per edge, with $r_{\mathrm{s}}=\tSixFone$, and a form fitted on these tilings ranks a separate set of \tSixFthreeN{} Penrose test tilings with $r_{\mathrm{s}}=\tSixFthree$. In the one-parameter form of Table~\ref{tab:baselines}, however, the same fraction gives $R^2=0.39$ for Penrose tilings, so it orders disorder levels without fixing the size of the fall. On the Pell path, which contains no forbidden patch, the linear isotropic loss coefficient is small but nonzero at four Pell orders, \tSixFfour{} with a 95\% interval excluding zero, and with a fifth order the interval contains zero. Within ensembles of random tilings the sample-to-sample scatter is predicted neither by $x$ nor by the forbidden-patch fraction.

\begin{figure}[tbp]\centering
\includegraphics[width=\textwidth]{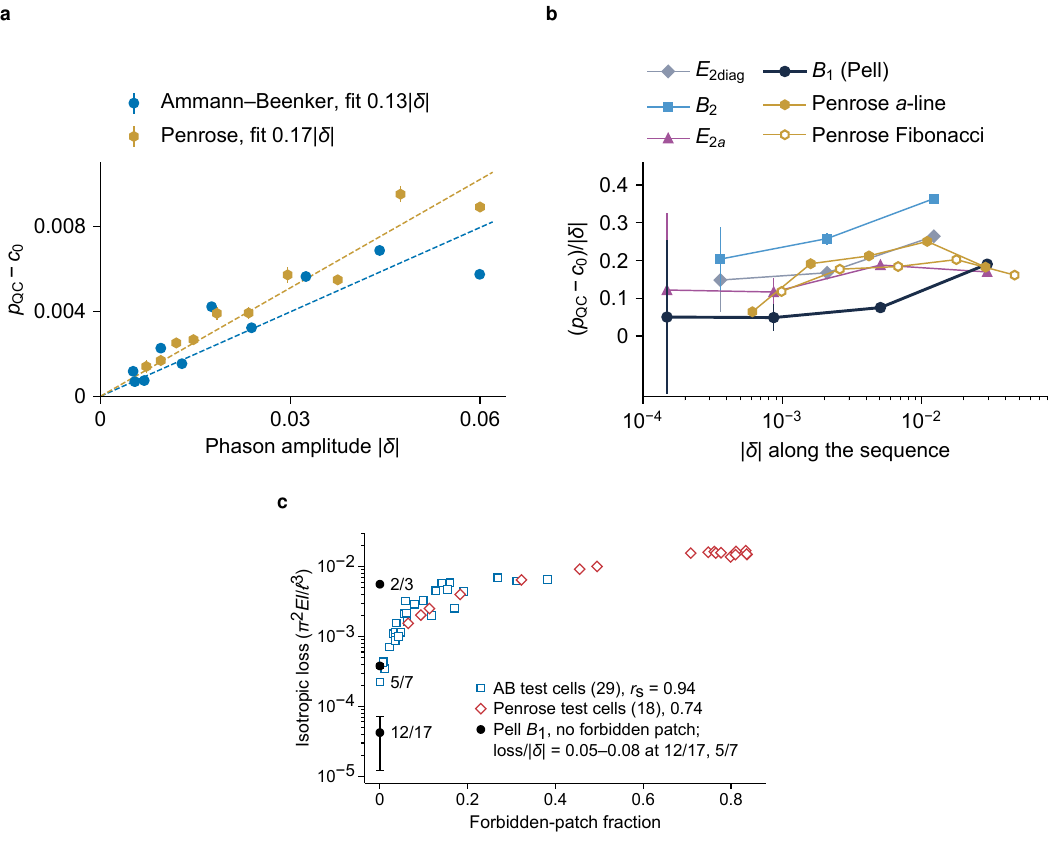}
\caption{\textbf{Isotropic loss across cells, approximant lines and test cells.} Here $c_0$ is the angular mean of the critical pressure and $p_{\mathrm{QC}}$ its quasicrystal value. (a) Isotropic loss, the deficit of the angular mean below the quasicrystal value, in \fvABCount{} primitive cells per class whose amplitude and patch fraction change together, with \fvABVmin--\fvABVmax{} vertices for Ammann--Beenker (circles) and \fvPenVmin--\fvPenVmax{} for Penrose (hexagons). Points average three window offsets and bars show their standard deviation. Dashed lines are through-origin linear fits, with slopes \fvABSlope{} and \fvPenSlope{}. (b) Isotropic loss coefficient along approximant sequences, lowest on the Pell path for $|\delta|$ below $10^{-2}$. Circles, squares, triangles and diamonds denote $B_1$, $B_2$, $E_{2a}$ and $E_{2\mathrm{diag}}$, and hexagons Penrose cells, filled on the $a$-line and open on the Fibonacci sequence. Bars on the Ammann--Beenker points span $[(0.79981-c_0)/|\delta|,(0.79987-c_0)/|\delta|]$, a sensitivity interval for the limiting pressure (Section~\ref{sec:cusp}). The Penrose sequences carry no bars, and cell size varies along each sequence. Pressures use two elements per edge and units of $\pi^2EI/\ell^3$. The ordered references are the assumed limits 0.79984 for Ammann--Beenker and 0.8106 for Penrose. (c) Isotropic loss, in units of $\pi^2EI/\ell^3$, of \tFourNab{} Ammann--Beenker and \tFourNpen{} Penrose test cells against the fraction of radius-two patches absent from the quasicrystal, with rank correlations $r_{\mathrm{s}}$. Each cell averages three window offsets. The rank correlations with the phason amplitude are \tFourDelAb{} and \tFourDelPen. Pell cells at 2/3, 5/7 and 12/17 (black) contain no forbidden patch, and their bars span the sensitivity interval of the limiting pressure.}\label{fig:isoscan}
\end{figure}

\noindent\textbf{\thesection.3 Test cells for the isotropic loss.} Beyond the fourfold splitting, the angular mean of the critical pressure lies below the quasicrystal value in the ten-cell scan of each class. No phason strain is invariant under $D_8$ or $D_{10}$, so no term linear in the phason strain can produce this loss, but the amplitude is a norm rather than a component, so over ten cells of comparable size per class the loss can still appear linear in it. The loss per unit amplitude is \isoABmin--\isoABmax{} for Ammann--Beenker and \isoPenmin--\isoPenmax{} for Penrose (Fig.~\ref{fig:isoscan}). Along the Pell path, which contains no forbidden patch, the coefficient is lower but not zero, \isoPellLo--\isoPellHi{} at 12/17 and 5/7, and at 29/41 the loss lies within the uncertainty of the limiting pressure. Amplitude and forbidden patches change together in the ten cells, so 29 Ammann--Beenker and 18 Penrose test cells of about $10^3$ vertices, none in the ten-cell scan, are selected by amplitude bin and patch fraction to separate them, with three window offsets each. The rank correlations of the loss are \tFourNewAb{} and \tFourNewPen{} with the forbidden-patch fraction and \tFourDelAb{} and \tFourDelPen{} with the amplitude (Fig.~\ref{fig:isoscan}(c)). Exactly pure $B_1$ cells, whose amplitudes of 0.02--0.04 exceed those of the 5/7, 12/17 and 29/41 Pell cells of Section~\ref{sec:cusp}.1, have a loss per unit amplitude of 0.012--0.023, including cells with 3.5--4.2\% forbidden patches. This is below the Pell coefficients, including 0.19 for the 41-vertex 2/3 cell at $|\delta|=0.029$ in the same sector, so neither the amplitude nor the patch fraction alone fixes the loss. Along the Pell path the coefficient itself falls with the amplitude, 0.19, 0.075 and 0.049 at 2/3, 5/7 and 12/17, and at 12/17 the sensitivity interval of the limiting pressure alone spans $\pm0.035$, so the Pell cells do not determine whether the loss stays linear at small amplitude. Relative to the ordered reference, the zero-load bulk modulus decreases with the patch fraction, by up to 46\% and 63\%, while the isotropic loss reaches only about 0.9\% and 2.1\%. Adding the bulk modulus changes $R^2$ by at most 0.008 once amplitude and patch fraction are known. About the isotropic reference, the transverse contraction in Eq.~(\ref{eq:contraction}) has no direct bulk contribution, because $e$ is traceless.

The loss separates into a zero-load stiffness contribution and a pressure-softening contribution. Let $\tau(\phi,p)$ be the lowest eigenvalue of the acoustic tensor at pressure $p$, and define $a_0(\phi)=\tau(\phi,0)$. The secant softening coefficient $g(\phi)=[a_0(\phi)-\tau(\phi,0.8)]/0.8$ gives the threshold estimate $\hat p_c(\phi)=a_0(\phi)/g(\phi)$. About the isotropic reference, with values $a_{0,\mathrm{ref}}$ and $g_0$, its first-order angular-mean shift is $\delta\hat p_c^{(0)}=\langle\delta a_0\rangle/g_0-a_{0,\mathrm{ref}}\langle\delta g\rangle/g_0^2$, where angle brackets denote the angular mean, and the two terms are the zero-load stiffness contribution and the pressure-softening contribution. This estimate follows the lowest eigenvalue of the acoustic tensor and reproduces the loss with Pearson correlations of 0.998 for Ammann--Beenker and 0.9995 for Penrose, whereas a projection onto the unperturbed transverse polarization gives only $-0.35$ and 0.31, because a strong $E_2$ phason mixes the polarizations. In Ammann--Beenker cells the pressure-softening contribution dominates, and in Penrose cells the zero-load stiffness contribution makes up about half. On the ten-cell scan the correlations of the loss with the phason amplitude and with the forbidden-patch fraction are 0.99 and 0.93 for Ammann--Beenker and both 0.98 for Penrose, so this scan does not separate them.

\noindent\textbf{\thesection.4 Size dependence.} For Ammann--Beenker, each size up to 32{,}476 vertices has 40 random tilings, the sizes 47{,}321, 73{,}071 and 129{,}904 have 24, and the size 189{,}284 has 8. The mean random-to-ordered threshold ratios at the last three sizes, $0.461\pm0.006$, $0.456\pm0.004$ and $0.454\pm0.009$, agree within their standard errors. Each Ammann--Beenker configuration is the end state of its own flip chain, started from the canonical tiling with its own seed. A chain runs at least $\max(200,0.1L^2)$ sweeps, with $L$ the cell length in edge units, and stops once the internal-space variance changes by less than 10\% between successive blocks of three of its ten chunks. The rule fixes the length of each chain. Supercells flip throughout the enlarged cell, so their disorder is not a copy of the parent cell. At fixed slope the decrease persists. The 12/17 cell and its $2\times2$ and $3\times3$ supercells give $0.583\pm0.007$, $0.536\pm0.005$ and $0.491\pm0.006$. The 29/41 cell and its supercells up to $4\times4$ give $0.517\pm0.005$, $0.485\pm0.005$, $0.461\pm0.006$ and $0.456\pm0.004$. If a $2\times2$ supercell behaved as four independent 47{,}321-vertex cells, its threshold would be the smallest of four parent values. The mean of that minimum over all sets of four of the 24 parent tilings is 0.440, against $0.454\pm0.009$ computed for the eight supercells. The two values differ by 1.6 standard errors of the supercell mean. For Penrose, each size has 16 chains with configurations kept after 3{,}000 and 4{,}500 sweeps. Resampling whole chains gives 95\% intervals of $[0.518,0.555]$, $[0.505,0.526]$, $[0.465,0.484]$, $[0.437,0.458]$ and $[0.424,0.435]$ for the five sizes from 644 to 30{,}254 vertices. These are close to the intervals that treat the 32 configurations as independent. Within each chain, the paired change of threshold and of internal-space variance from 3{,}000 to 4{,}500 sweeps is not resolved from zero at any size, at 95\% confidence. The 189{,}284-vertex cell is a $2\times2$ supercell of the 47{,}321-vertex cell, so it shares that ordered threshold, as the 12/17 and 29/41 supercells reproduce their parent values to $10^{-9}$. The ordered Ammann--Beenker approximants stay within \abCanonSpread{} of one another in units of $\pi^2EI/\ell^3$. The mean linear threshold of the random tilings decreases from \abRatioSmall{} to \abRatioLarge{} of the ordered value between 1{,}393 and \abVmax{} vertices for Ammann--Beenker, and from \penRatioSmall{} to \penRatioLarge{} between 644 and \penVmax{} vertices for Penrose. At the largest Ammann--Beenker size, the mean critical pressure of the random tilings is \abRandomAbs{} in units of $\pi^2EI/\ell^3$ and the largest individual value is \abRandomMaxLarge. Both lie below the square-lattice threshold, the lowest periodic threshold in the survey. For Ammann--Beenker, chains five times longer, 5{,}200 sweeps at 12{,}537 vertices and 13{,}500 at 32{,}476, give mean thresholds of $0.401\pm0.011$ and $0.385\pm0.006$ in units of $\pi^2EI/\ell^3$, against $0.393\pm0.005$ and $0.388\pm0.004$ for the 40 tilings of standard chain length. Each Penrose size has two samples from each of 16 flip chains, with four elements per edge. The scatter between samples decreases with size. Penrose chains of 3{,}000 to 15{,}000 sweeps at 1{,}686 and 4{,}414 vertices show no trend, with mean thresholds of 0.427, 0.406, 0.418, 0.418, 0.412 and 0.378, 0.383, 0.394, 0.384, 0.390 in the same units. For every random Ammann--Beenker tiling the threshold varies by at most \abKspread\% across the sampled wavevectors, as expected for a localized mode. For the random Penrose tilings the same spread is at most 0.17\% at 644 vertices and 0.01\% from 4{,}414 vertices on, against 0.9--12\% for the ordered cells.

\noindent\textbf{\thesection.5 Force concentration.} The force analysis covers all 280 Ammann--Beenker tilings of Section~\ref{sec:dis}.4, at the nine sizes from 1{,}393 to 189{,}284 vertices. At unit pressure we record the axial force $N$ of every edge, averaged over its two elements, and $n_{\max}=\max_e(-N_e/p\ell)$. The critical mode is recomputed at the zone center with the two uniform translations removed, and its elastic energy is summed per edge. Table~\ref{tab:wl} lists the result. The product $p_cn_{\max}$ has mean 2.41 and standard deviation 0.16 over 280 tilings, and its size means change by less than 5\% from 1{,}393 to 189{,}284 vertices, while $p_c$ falls by 22\%. The ordered 12/17 and 29/41 frames, with a macroscopic critical mode, have $n_{\max}=1.68$ and $p_cn_{\max}=1.35$. For Penrose tilings of 644 and 1{,}686 vertices at four elements per edge, the 32 configurations per size of Fig.~\ref{fig:disorder}(b) of the main text, two from each of 16 chains, give $p_cn_{\max}=2.43\pm0.17$ and $2.41\pm0.16$, with within-size correlations of $p_c$ with $1/n_{\max}$ of 0.76 and 0.67; the ordered Penrose frames give 1.65 and 1.59. Their near-critical zone-center modes carry their energy on about five edges, and the edge with the largest share is among the five most compressed in 94\% and 81\% of the configurations and among the twenty in all. Up to 30{,}254 vertices, with the same sampling, the mean $n_{\max}$ rises from 5.66 to 7.02 while $p_cn_{\max}$ stays between 2.39 and 2.44, against 1.51 to 1.65 for the ordered frames; the within-size correlations at 4{,}414, 11{,}556 and 30{,}254 vertices are 0.70, 0.51 and $-0.05$ (Table~\ref{tab:wl}). At 30{,}254 vertices the spread of $p_c$ is 3.8\% of its mean, the smallest of the series, the correlation is not resolved, with a chain-bootstrap interval of $-0.34$ to 0.23, and the edge with the largest share of mode energy is among the five most compressed in 47\% of the configurations. For a single strut of length $\ell$ under force $n_{\max}p\ell$, the Euler load gives $p_cn_{\max}=(\ell/\ell_{\mathrm{e}})^2$ in these units for an effective length $\ell_{\mathrm{e}}$, so the random tilings correspond to $\ell_{\mathrm{e}}=0.64\ell$, between the clamped value $0.5\ell$ and the pinned value $\ell$. Within each Ammann--Beenker size with at least 24 tilings, $p_c$ correlates with $1/n_{\max}$ at 0.49 to 0.64, so the force concentration explains 24 to 41\% of the sample-to-sample variance. Global measures of the internal-space geometry correlate with $n_{\max}$ at 0.35 or less within each Ammann--Beenker size up to 32{,}476 vertices. In the Ammann--Beenker tilings the mode energy has a participation of 3.7 to 4.4 edges. The edge with the largest share is the most compressed or nearly so: its compression is 0.92 to 0.99 of $n_{\max}$ (medians), it ranks among the five most compressed edges in 68 to 88\% of the tilings, and among the twenty in 96 to 100\%.

\begin{table}[tbp]\centering
\caption{Force concentration in random Ammann--Beenker and Penrose tilings at slenderness 0.03. $n$ counts tilings, $\bar p_c$ is the mean linear threshold in units of $\pi^2EI/\ell^3$, $\bar n_{\max}$ the mean largest compressive edge force $n_{\max}$ per unit pressure and edge length, and $r$ the correlation of $p_c$ with $1/n_{\max}$ within the size. The product $p_cn_{\max}$ is evaluated per tiling and given as mean $\pm$ standard deviation across tilings. Top-five edge is the fraction of tilings in which the edge with the largest share of mode energy is among the five most compressed. Ammann--Beenker mode diagnostics are given up to 47{,}321 vertices. Penrose rows use four elements per edge and two configurations from each of 16 chains.}\label{tab:wl}
\begin{tabular}{lcccccc}\hline
Vertices & $n$ & $\bar p_c$ & $\bar n_{\max}$ & $p_cn_{\max}$ & $r$ & top-five edge \\\hline
1{,}393 & 40 & 0.466 & 5.09 & $2.36\pm0.17$ & 0.64 & 0.83 \\
5{,}572 & 40 & 0.428 & 5.60 & $2.39\pm0.15$ & 0.51 & 0.88 \\
8{,}119 & 40 & 0.414 & 5.82 & $2.40\pm0.15$ & 0.55 & 0.70 \\
12{,}537 & 40 & 0.393 & 6.19 & $2.42\pm0.17$ & 0.60 & 0.85 \\
32{,}476 & 40 & 0.388 & 6.24 & $2.42\pm0.16$ & 0.49 & 0.68 \\
47{,}321 & 24 & 0.378 & 6.40 & $2.41\pm0.13$ & 0.60 & 0.83 \\
73{,}071 & 24 & 0.369 & 6.70 & $2.46\pm0.17$ & 0.51 & -- \\
129{,}904 & 24 & 0.365 & 6.67 & $2.43\pm0.12$ & 0.57 & -- \\
189{,}284 & 8 & 0.363 & 6.82 & $2.47\pm0.15$ & 0.16 & -- \\
\hline
\multicolumn{7}{l}{Penrose} \\
644 & 32 & 0.433 & 5.66 & $2.43\pm0.17$ & 0.76 & 0.94 \\
1{,}686 & 32 & 0.416 & 5.82 & $2.41\pm0.16$ & 0.67 & 0.81 \\
4{,}414 & 32 & 0.383 & 6.29 & $2.40\pm0.13$ & 0.70 & 0.72 \\
11{,}556 & 32 & 0.362 & 6.62 & $2.39\pm0.15$ & 0.51 & 0.66 \\
30{,}254 & 32 & 0.347 & 7.02 & $2.44\pm0.15$ & $-0.05$ & 0.47 \\
\hline\end{tabular}
\end{table}

\begin{figure}[tbp]\centering
\includegraphics[width=0.9\textwidth]{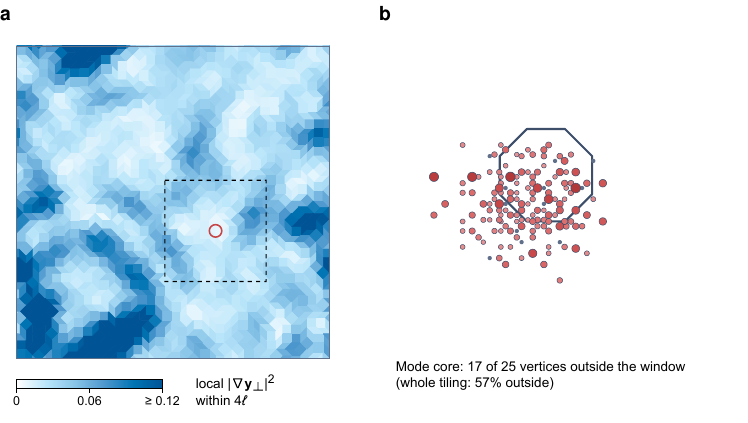}
\caption{\textbf{Phason gradient and internal-space position of a critical mode.} (a) Local phason gradient of a random Ammann--Beenker tiling, with $y_\perp$ the internal-space height whose fitted gradient is $G_i$ in Section~\ref{sec:methods}. The ring marks the maximum of the critical mode and the box the region analyzed in (b). The mean local gradient within 2.6 edge lengths of the mode maximum lies below the median of this tiling. Colors show the squared Frobenius norm of an unweighted local gradient fit within four edge lengths, whereas the coordinate $x$ of Eq.~(\ref{eq:law}) of the main text uses the weighted fit of Section~\ref{sec:methods}. (b) Internal-space positions of the vertices in the box, weighted by their squared mode displacement, with the canonical acceptance window $\mathcal W$. Red points have a mode weight of at least 5\% of the maximum, with size proportional to the weight, and blue points lie below. In the full tiling, 57\% of the vertices lie outside $\mathcal W$. The mode core comprises the 25 vertices within 2.6 edge lengths of the mode maximum, and the box contains 147 vertices.}\label{fig:gradfield}
\end{figure}

\noindent\textbf{\thesection.6 Gradient field and mode location.} Unbiased tile flips move the tiling away from the canonical one at fixed mean slope, and each flip can either raise or lower the critical pressure. Long flip runs multiply the forbidden patches until, in the equilibrated random tilings of the patch atlas test, six Ammann--Beenker and six Penrose cells of \phiTwoCellN{} vertices with two configurations each, \phiTwoEqMin--100\% of the vertices have a forbidden radius-two neighborhood. The critical mode of a random tiling is then a localized beam deformation. For the 12/17 tiling of Fig.~\ref{fig:gradfield}, the participation ratio of Section~\ref{sec:methods} uses all 4{,}179 finite-element nodes, intermediate nodes included. The local phason gradient orders pressures across tilings, but within one tiling it does not locate this mode (Fig.~\ref{fig:gradfield}).

\section{Icosahedral frames}\label{sec:icosa}
Rational approximants of the Ammann--Kramer--Neri tiling are computed as rigid-jointed frames of the same slenderness, with two elements per edge and pressures in units of $EA\lambda_E/\ell^2=\pi^2EI/\ell^4$, where $\lambda_E=\pi^2EI/(EA\ell^2)$ is the Euler strain of one edge. The three-dimensional geometric stiffness includes the axial, shear, moment and twist terms of the corotational beam, and it passes the element rigid-rotation test to machine precision in every frame. At zero load, both phason irreps split the tangent stiffness at first order. Under pressure, the ordered approximants of 576, 2{,}440 and 10{,}336 vertices have thresholds of 0.934, 0.927 and 0.926, and a long-wave mode is the lowest computed threshold. Local modes lie 1.1\% above it at 10{,}336 vertices and 0.14\% above it in a tetragonal approximant of 6{,}388 vertices. The loaded fourfold-type anisotropy of the cubic series does not follow a signed law in the phason strain, so the loaded first-order selection remains a planar result. Sixteen random tilings per size give mean thresholds of 0.618, 0.535 and 0.482, which is 33.8, 42.3 and 48.0\% below the ordered value, and the decrease with size is resolved for both adjacent pairs. Every tiling has a local zone-center mode, with a median effective participation $N_{\mathrm{eff}}$ (Section~\ref{sec:methods}) of about five finite-element nodes. One 576-vertex tiling has an effective participation of 51 nodes, and all other values are at most 40. Refinement to four elements per edge, tested on four tilings, lowers the ordered thresholds by 0.37--0.38\% and the high-flip thresholds by 1.1--1.4\%, changes the reduction by at most 0.6 percentage points and leaves the long-wave mode lowest in every ordered cell. These statistics describe fixed-length flip chains, with 30{,}000, 100{,}000 and 400{,}000 accepted flips at 576, 2{,}440 and 10{,}336 vertices, about 52, 41 and 39 per vertex, and are finite-chain samples in the sense of Section~\ref{sec:methods}. In three dimensions every direction has a doubly degenerate transverse polarization, so the simple-branch hypothesis of the lemma does not hold. Pooled over flip levels, the internal-space variance ranks the threshold strongly, but this ranking mainly reflects the flip count, and at fixed high flip count the internal-space measures do not rank the threshold. The centered window excess translates the internal lifts so that their centroid matches the canonical one and takes the largest outward signed distance over all vertices and window facets. Its rank correlation with the threshold is $-0.09$ at 10{,}336 vertices and averages $-0.28$ across sizes, so the internal-space measures separate flip levels without ordering configurations at fixed flip count.

\section{Robustness of the thresholds}\label{sec:robust}
\noindent\textbf{\thesection.1 Mesh.} From two to four elements per edge, the angular mean $c_0$ of \meshTwoFourN{} ordered cells falls by \meshTwoFourLo--\meshTwoFourHi\% and the fourfold splitting of Pell cells shifts by less than 0.5\%. From four to eight elements $c_0$ of \meshTwoEightN{} of these cells falls by a further \meshFourEight\%, so by \meshTwoEightLo--\meshTwoEightHi\% from two to eight. The linear thresholds of the six random tilings of Section~\ref{sec:nonlinear}.3 fall by 1.0--1.5\% from two to four elements, and that of the tiling refined to eight elements by a further 0.1\%. The isotropic loss per unit phason amplitude of five Ammann--Beenker cells rises from \tMeshIsoA{} to \tMeshIsoB{} from two to four elements, with the same ordering, so the coefficients in the main text are two-element values.

\noindent\textbf{\thesection.2 Numerical precision and Bloch coverage.} The eigenproblem is solved as the largest real eigenvalue of $K^{-1}H$, with $K$ the reference stiffness and $H$ the geometric stiffness of the prestress. Systems with at most 2{,}500 degrees of freedom use a dense generalized solver; larger ones use sparse LU factorization of $K$ and implicitly restarted Arnoldi iteration (four eigenvalues, tolerance $10^{-10}$). For two $B_1$ cells (12/17, 29/41), two $E_{2a}$ 12/17 tilings and two $E_{2a}$ 29/41 offsets the long-wave calculation is repeated at 24 directions and four wavevector steps, $\Delta q=0.002$ to 0.00025, with a tighter tolerance of $10^{-12}$, 64 Krylov vectors and a fixed start vector. The normalized generalized residual $\|Hv-\mu Kv\|/(\|Hv\|+|\mu|\|Kv\|)$ stays below $2.2\times10^{-9}$. The tighter setting changes $h_4$ by less than $10^{-11}$, and 24 instead of 8 directions change the three-step value by less than $10^{-9}$. The three-step extrapolation used for the phase averages differs from a four-step one by at most $5.2\times10^{-9}$, which is 0.2\% of the 29/41 $E_{2a}$ average. Over the full Brillouin zone of the ordered $B_1$ 5/7, 12/17 (32$\times$32 grids) and 29/41 (24$\times$24) cells, the lowest threshold at each distance from the zone center rises over the whole zone at 12/17 and 29/41, and over the first 14 of 16 grid steps at 5/7. The lowest grid values lie at the points nearest the zone center, on the acoustic branch. Beyond three grid steps from it they exceed the long-wave minimum by 8.8, 10.9 and 18.7 times $|h_4|$. No lower microscopic branch appears on these grids.

\noindent\textbf{\thesection.3 Slenderness.} The ordered threshold in units of $\pi^2EI/\ell^3$ changes by less than 1\% from slenderness 0.015 to 0.10. Over the same range the fourfold splitting per unit amplitude, $|h_4|/|\delta|$, of the $B_1$ and $B_2$ cells at 5/7 and 12/17 varies by at most 19.4\% of its smallest value, the largest change being 0.386--0.460 at $B_1$ 5/7. The $E_{2a}$ splitting at 12/17, averaged over three window offsets, is 18.4\%, 7\%, 2\% and 5\% of the $B_1$ splitting at 0.015, 0.03, 0.06 and 0.10. These two-element three-offset averages, whose four-element shift is about 0.035 of the $B_1$ splitting at 12/17, lie within the scatter of a mean over three offsets, about 20\% of the $B_1$ splitting at slenderness 0.03, given the per-tiling scatter of the exact 12/17 average (Table~\ref{tab:e2avg}). Twelve equilibrated random tilings of 1{,}393 vertices give means and standard errors of $0.367\pm0.012$, $0.453\pm0.012$, $0.601\pm0.007$ and $0.683\pm0.007$ at 0.015, 0.03, 0.06 and 0.10, against ordered thresholds of 0.800, 0.800, 0.797 and 0.793. Relative to the ordered threshold these tilings amount to \tSlendA, \tSlendB, \tSlendC{} and \tSlendD{} on average (Fig.~\ref{fig:scope}(d) of the main text), because localized and long-wave thresholds respond differently to the bending-to-axial stiffness ratio $EI/(EA\ell^2)$. For the same twelve tilings, held fixed, the mean largest compressive edge force falls from 6.38 to 5.25, 3.86 and 3.24 at 0.015, 0.03, 0.06 and 0.10, and it falls in every tiling, while the mean $p_cn_{\max}$ is 2.32, 2.36, 2.32 and 2.21. Stiffer struts thus spread the axial load, and the threshold follows the force concentration as in Section~\ref{sec:dis}.5. The reduction by disorder depends far more on slenderness than the fourfold coefficients do. At 0.10 the Euler--Bernoulli frame is an idealization, and shear deformation and finite joints are not included.

\noindent\textbf{\thesection.4 Objectivity.} The planar corotational shear term and its effect are given in Section~\ref{sec:methods}. For icosahedral frames the terms beyond the axial one are not small, so all three-dimensional results use the complete operator.

\section{Nonlinear response}\label{sec:nonlinear}
\noindent\textbf{\thesection.1 Exact references.} The macroscopic threshold of the square lattice under conservative hydrostatic pressure is $p_c=(2x)^2/\pi^2$ with $\tan x=2x$, which gives 0.55059, and its post-buckling path is an elastica quadrature. The first solver matches this path to within $2.6\times10^{-5}$ at slenderness 0.003. For the square lattice at slenderness 0.03, the bifurcation pressure of the nonlinear path, $p_{\mathrm{NL}}$, exceeds the linear threshold $p_{\mathrm{lin}}$ by $p_{\mathrm{NL}}/p_{\mathrm{lin}}-1=1.10\lambda_E$, with $\lambda_E=\pi^2EI/(EA\ell^2)$ the Euler strain of one edge, and this shift scales approximately with the square of the slenderness.

\noindent\textbf{\thesection.2 Ordered frames.} On the lower of the two fourfold channels, the macroscopic shear modes whose thresholds differ by $2|h_4|$, the fitted branch of the Pell cells follows $p/p_{\mathrm{NL}}-1\simeq b_2\psi^2$ near the bifurcation. Here $p_{\mathrm{NL}}$ is the nonlinear bifurcation pressure and $\psi$ the root-mean-square edge chord rotation about the mean joint rotation. At 5/7, $b_2=1.53$--1.60 covers both solvers, the fit windows and subtraction of the fundamental-path rotation, and at 12/17 it is 1.67--1.70. The peak-to-peak range of the fourth harmonic, $2|h_4|$, is $4.57\times10^{-3}$ and $5.6\times10^{-4}$ on the nonlinear paths, against linear values of $4.59\times10^{-3}$ and $5.5\times10^{-4}$, so the nonlinear and linear splittings agree within 2\%. The 5/7 approximant retains a mirror symmetry and bifurcates supercritically, and its branch shows no limit point up to edge chord rotations of 0.26 and 0.35~rad, the ends of the paths followed by the two solvers. The single-channel 12/17 branch has a limit near 1.4\% above $p_{\mathrm{NL}}$ and the second channel destabilizes one branch, whereas all 48 of the $B_1$ 12/17 paths with random joint displacements remain stable up to an element chord rotation of 0.35~rad, the end of the followed paths. In commensurate supercells to 16 cells the homogeneous branch stays stable for the square lattice and for 5/7. Generic $B_2$ and $E_2$ cuts have no sharp bifurcation, and at one window offset each they reach an edge chord rotation of 0.05~rad at 0.81--0.82 of their linear threshold ($B_2$ 5/7, $E_{2a}$ 5/7 and 12/17).

\noindent\textbf{\thesection.3 Random tilings.} Six tilings of 1{,}393 vertices at four elements per edge have a first local fold at 0.538--0.572, where the largest edge chord rotation is 0.23--0.38~rad and the largest element rotation, the chord rotation of a single beam element, 0.38--0.56~rad. Each tiling reaches an edge chord rotation of 0.05~rad at 0.54--0.77 of its own linear threshold, and Fig.~\ref{fig:scope}(c) of the main text shows the paths up to the first fold. The mean fold pressure is \tNfoldMean, at \tNfoldLo--\tNfoldHi{} times the linear threshold of each tiling. Against the ordered frame of this size the reduction is \tNpenLin\% between the linear thresholds and \tNpenFold\% between the fold and the ordered bifurcation. For one random tiling the two solvers give the same first fold, 0.541571, at four elements. With refinement from two to four and eight elements, the fold of the Hermite-beam solver decreases through 0.5487, 0.5416 and 0.5411. At eight elements the primary path acquires a negative tangent direction between the stored points at 0.484 and 0.516, below its sampled turning point at 0.5434, so the solvers are compared at two and four elements. The two solvers place the 5/7 Pell bifurcation at 0.798896 and 0.798893 at two elements per edge and at 0.795913 and 0.795910 at four, and the fold of that random tiling at 0.548709 and 0.548707 at two elements.

\noindent\textbf{\thesection.4 Imperfections.} For the followed imperfect ordered paths, sensitivity is measured at an element rotation of 0.35~rad. At a mode-shaped imperfection of 0.01 rms element rotation, the load there decreases by 3.3--3.5\% on the Pell cells. Random tilings have lower absolute pressure at every amplitude, and their relative sensitivity is mixed.

\section{Twelvefold frame}\label{sec:dtwelve}
\noindent\textbf{\thesection.1 Phason response.} A twelvefold cut-and-project frame of squares, triangles and $30^\circ$ rhombi carries a conformal and a traceless phason pair, where the conformal pair maps physical to internal space by a rotation and a uniform scaling. The traceless pair gives no splitting, with residuals falling as $|\delta|^{\dtwelveCDslope}$, whereas the conformal pair splits the critical pressure with exponent \dtwelveSlope{} over four approximants, not linearly.

\noindent\textbf{\thesection.2 Macroscopic-mode condition.} Macroscopic instability and microscopic buckling of periodic cellular solids are distinct conditions \cite{ohno_microscopic_2002,triantafyllidis_comparison_1993}, and in the tested ordered eightfold and tenfold cells the lowest computed thresholds are long-wave modes. The twelvefold frame is stretching-dominated, and its threshold is close to that of single-strut buckling. In units of $\pi^2EI/\ell^3$ its unloaded in-plane shear modulus is 138 and its critical pressure 1.46. For the fourth- and fifth-order approximants, of 239 and 898 vertices with conformal phason amplitudes 0.00515 and 0.00138, the long-wave thresholds 1.4517 and 1.4575 lie 0.41\% and 0.03\% below the zone-center thresholds 1.4577 and 1.4579, whose modes are rotation-rich cell-scale patterns. The lowest eigenvalue of the loaded acoustic tensor vanishes at the long-wave threshold with a transverse polarization, but the loaded shear stiffness does not soften gradually: at the fourth order it is about 122 at $p=1.40$, 96\% of the threshold, and it then falls as $\rho_\Gamma/(p_\Gamma-p)$, a pole of residue $\rho_\Gamma$ at the zone-center threshold $p_\Gamma$. The long-wave instability is therefore induced by the coupling of uniform shear to the cell-scale mode, and the pole residue falls 15-fold between the two cells, close to the squared ratio of the conformal phason amplitudes, 13.9. Condensing the cell-scale mode, whose stiffness vanishes as $\sigma_\Gamma(p_\Gamma-p)$, adds $-|\gamma|^2/[\sigma_\Gamma(p_\Gamma-p)]$ to the acoustic stiffness, where $\gamma$ couples uniform shear to that mode. A coupling $\gamma$ linear in the conformal amplitude then gives a residue, and a pole-induced splitting, of quadratic order, whereas a linear anisotropy of the background stiffness enters the root only at third order. Near $p_\Gamma$ the transverse stiffness is $\tau_{\mathrm b}(\phi)-\rho_\Gamma(\phi)/(p_\Gamma-p)$, with background stiffness $\tau_{\mathrm b}$ and $\rho_\Gamma=|\gamma|^2/\sigma_\Gamma$, so the root lies at $p_\Gamma-p_c(\phi)\simeq\rho_\Gamma(\phi)/\tau_{\mathrm b}(\phi)$, and a first-order change of $\tau_{\mathrm b}$ shifts $p_c$ by $\rho_\Gamma\,\delta\tau_{\mathrm b}/\tau_{\mathrm b}^2$. This is consistent with the quadratic splitting, although two cells do not fix the exponent of the residue. Because the rule assumes a macroscopic branch that softens independently of cell-scale modes, this frame lies outside its condition. Symmetry permits a linear conformal coupling but does not require a nonzero coefficient.

\section{Strength, stiffness and load state}\label{sec:design}
Buckling strength and stiffness at equal relative density place the quasicrystalline frames among periodic lattices, and their response also depends on load direction and geometric imperfections. All thresholds use the beam operator of Section~\ref{sec:methods}, with $\ell=1$, $EA=1$, $EI=r^2/4$ and two elements per edge unless stated, so $r$ stands for the slenderness $r/\ell$ in this section. The threshold $p_c$ is the critical multiplier of a stress state of unit magnitude, in units of $\pi^2EI/\ell^3$, and equals the critical pressure under hydrostatic stress. A rectangular strut with the same $I/A$ has $t/\ell=\sqrt3\,r$, which gives the relative density $\rho=\sqrt3\,r\,\bar\ell$, where $\bar\ell$ is the edge length per unit area and node overlap is neglected. The critical stress then follows $\sigma_c/E_s=p_c(\pi^2/12)(t/\ell)^3=B\rho^3$ with $E_s$ the Young's modulus of the strut material, $E$ in the main text, and $B=p_c\pi^2/(12\bar\ell^3)$, and a modulus follows $M/E_s=\hat M\,t/\ell$ with $\hat M$ computed at $EA=1$.

\noindent\textbf{\thesection.1 Reference lattices.} The reference set contains the square, 45$^\circ$ rhomb, triangular, kagome, hexagonal and 60$^\circ$ rhombille lattices. Each runs through the same operator with its own edge directions, on a $24\times24$ Bloch grid and twelve long-wave directions, at two and eight elements per edge. An exact beam-column member stiffness with no discretization reproduces all six hydrostatic thresholds at eight elements within 0.008\%. Two elements raise the square threshold by 0.21\% and the triangular threshold by 1.5\%, so the reference values below use eight. At $r/\ell=0.005$ the operator gives the coefficients of Table~\ref{tab:design-hag}, which agree with the published values \cite{haghpanah_buckling_2014} within 1\% except for the equibiaxial triangular grid. Rotation-only modes of this grid obey $6(\sin f-f\cos f)+\Sigma(f-\sin f)=0$, with $f^2=12S/\sqrt3$, $S=(\sigma/E_s)(\ell/t)^3$ and $\Sigma$ the sum of the Bloch phase factors $e^{i\mathbf{k}\cdot\mathbf{a}}$ over the six neighbors. The M-point mode, $\Sigma=-2$, gives $S=2.395$, the published value, and the K-point mode, $\Sigma=-3$, a three-sublattice rotation, gives $S=2.147$, which is 10.35\% lower.

\begin{table}[tbp]\centering
\caption{Reference lattices against published coefficients $S=(\sigma/E_s)(\ell/t)^3$, at $r/\ell=0.005$ and eight elements per edge.}\label{tab:design-hag}
\begin{tabular}{lcccc}\hline
Lattice and state & Published & Present & Gap (\%) & Wavevector \\\hline
Square, equibiaxial & 0.453 & 0.4528 & $-$0.03 & long-wave \\
Square, pure shear & 0.493 & 0.4930 & +0.00 & long-wave \\
Triangular, equibiaxial & 2.395 & 2.1471 & $-$10.35 & K $(\tfrac13,\tfrac23)$ \\
Triangular, pure shear, compression along $x$ & 2.099 & 2.0894 & $-$0.46 & $(0.458,0.708)$ \\
Triangular, pure shear, compression along $y$ & 3.213 & 3.2147 & +0.05 & M $(0,\tfrac12)$ \\
Hexagonal, equibiaxial & 0.175 & 0.1756 & +0.36 & M $(0,\tfrac12)$ \\
Hexagonal, flower mode & 0.198 & 0.1996 & +0.81 & $(\tfrac13,\tfrac13)$ \\
\hline\end{tabular}
\end{table}

\begin{figure*}[tbp]\centering
\includegraphics[width=\textwidth]{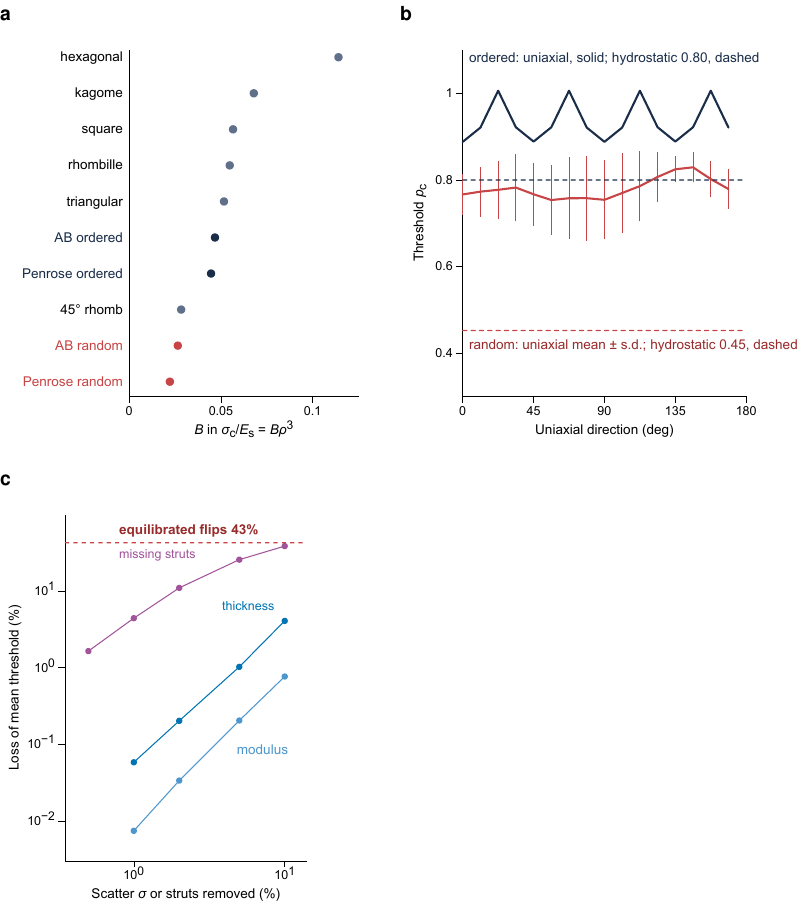}
\caption{\textbf{Strength, load state and imperfections.} (a) Buckling strength coefficient, from the linear threshold, at equal density for reference lattices, ordered tilings and equilibrated random tilings at slenderness 0.03. Random points average 12 Ammann--Beenker and six Penrose tilings, and Table~\ref{tab:design-map} gives the means over 24. (b) Uniaxial and hydrostatic thresholds $p_c$, in units of $\pi^2EI/\ell^3$, of ordered and random 12/17 tilings. (c) Loss of the mean linear threshold of the ordered 12/17 tiling under strut scatter and at equal density under missing struts, with the loss from equilibrated tile flips.}\label{fig:design}
\end{figure*}

\noindent\textbf{\thesection.2 Strength against density.} These thresholds give the coefficient $B$ in Table~\ref{tab:design-map}, in which the hexagonal lattice has the largest value and the ordered Ammann--Beenker and Penrose frames lie below every reference lattice except the 45$^\circ$ rhomb, so quasicrystalline order does not raise the buckling strength per density. At relative density $\rho$ the buckling coefficient $B$ \cite{haghpanah_buckling_2014}, defined by $\sigma_c/E_s=B\rho^3$, is 0.114 for hexagonal, 0.068 for kagome, 0.057 for square, 0.055 for rhombille, 0.052 for triangular, 0.047 for Ammann--Beenker, 0.045 for Penrose and 0.028 for $45^\circ$ rhomb frames (Fig.~\ref{fig:design}(a)). Stiffness and strength can separate, as in three-dimensional isotropic architectures, where giving up at most 42\% of the modulus of a stiffness-optimal plate material can raise uniaxial buckling strength up to 7.7-fold \cite{wang_3d_2021}. Among tilings of their own tiles, the quasicrystalline frames combine bulk stiffness with an isotropic elastic tensor. Like the hexagonal honeycomb \cite{symons_imperfection_2008}, the ordered frames are stretching-dominated under pressure and bending-dominated in shear \cite{deshpande_foam_2001}, with density exponents of 1.00--1.07 and 3.00. The bulk response has $K/(E_s\rho)=0.213$ at 12/17, which is 85\% of the ideal 0.25, and a density exponent of 1.00, while the shear response has a density exponent of 3.00, as in the hexagonal and rhombille lattices. The fourfold elastic amplitude $|R_0|$ defined in Section~\ref{sec:design}.3 is 0.094\% of the isotropic shear part $T_0$ at 12/17, against 99.5\% in the square lattice. Exact elastic isotropy also holds in the triangular, kagome, hexagonal and rhombille lattices, so the quasicrystal is distinguished only within tilings of its own tiles.

Random tilings of those tiles keep the same $\bar\ell$ and $\rho$, so their loss of threshold passes directly to $B$ (Table~\ref{tab:design-map}). For an Ammann--Beenker frame at slenderness 0.03, with relative density \tDesRho, the critical stress $\sigma_c$ is \tDesSigOrd{} of $E_s$ when ordered and \tDesSigRand{} when averaged over 12 random tilings. Over 24 equilibrated tilings per class, random Ammann--Beenker tilings of 1{,}393 vertices have $B=0.027$, and random Penrose tilings of 1{,}686 vertices have $B=0.022$. On average, the same 12/17 tilings lose 73.2\% of $K$ and 4.1\% of the shear modulus, the pattern reported for imperfect hexagonal honeycombs \cite{symons_imperfection_2008}, and the peak strut strain per unit pressure rises from 1.73 to 11.2 over the 24 tilings of Table~\ref{tab:design-map}. In these random tilings the bulk and threshold losses therefore occur together. Random Voronoi honeycombs show a reduction of the same kind, being about 30\% weaker in uniaxial compression than periodic hexagonal honeycombs of equal density, because a few cell walls carry higher strains \cite{silva_effects_1997}. About the isotropic reference, the transverse contraction in Eq.~(\ref{eq:contraction}) has no direct bulk contribution. The threshold loss itself depends on slenderness. At 12/17 the random-to-ordered ratio follows Section~\ref{sec:robust}.3, and on the Penrose cell it is 0.38, 0.50, 0.67 and 0.82 at $r/\ell=0.015$, 0.03, 0.06 and 0.10, with six tilings. The ordered thresholds shift by only 0.9\% at 12/17 and 1.0\% for Penrose over the same range, so this dependence arises from the random tilings.

\begin{table}[htbp]\centering
\caption{Strength and stiffness map at $r/\ell=0.03$. Reference lattices use eight elements per edge and tilings use two. Random thresholds are means over 24 equilibrated tilings. Exponents are $\mathrm{d}\ln M/\mathrm{d}\ln\rho$ for $r\le0.045$, with four tilings for the random 12/17 row. Mode identifies the critical wavevector or mode type. Hexagonal and kagome lattices buckle at M, and the triangular lattice at K. The other reference lattices and the ordered tilings have long-wave thresholds. Random tilings have localized modes with nearly wavevector-independent thresholds (Section~\ref{sec:dis}.4). Exp.\ $K$ and Exp.\ $G$ are the density exponents of the bulk modulus and of the shear modulus averaged over direction.}\label{tab:design-map}
\begin{tabular}{lcccccccc}\hline
Frame & $\bar\ell$ & $\rho$ & $p_c$ & Mode & $B$ & $K/(E_s\rho)$ & Exp.\ $K$ & Exp.\ $G$ \\\hline
Hexagonal & $2/\sqrt3$ & 0.060 & 0.2135 & M & 0.114 & 0.250 & 1.00 & 3.00 \\
Kagome & $\sqrt3$ & 0.090 & 0.4290 & M & 0.068 & 0.250 & 1.00 & 1.00 \\
Square & $2$ & 0.104 & 0.5506 & long-wave & 0.057 & 0.250 & 1.00 & 1.82 \\
Rhombille & $4/\sqrt3$ & 0.120 & 0.8204 & long-wave & 0.055 & 0.250 & 1.00 & 3.00 \\
Triangular & $2\sqrt3$ & 0.180 & 2.6105 & K & 0.052 & 0.250 & 1.00 & 1.00 \\
45$^\circ$ rhomb & $2\sqrt2$ & 0.147 & 0.7787 & long-wave & 0.028 & 0.001 & 3.00 & 2.18 \\
AB 12/17 ordered & 2.4142 & 0.125 & 0.7995 & long-wave & 0.0467 & 0.213 & 1.00 & 3.00 \\
AB 12/17 random & 2.4142 & 0.125 & 0.456 [0.442, 0.468] & localized & 0.0266 & 0.057 & 1.19 & 2.99 \\
AB 29/41 ordered & 2.4142 & 0.125 & 0.7998 & long-wave & 0.0467 & 0.213 & 1.00 & 3.00 \\
AB 29/41 random & 2.4142 & 0.125 & 0.411 [0.400, 0.421] & localized & 0.0240 & 0.053 & -- & -- \\
Penrose 1{,}686 ordered & 2.4622 & 0.128 & 0.8097 & long-wave & 0.0446 & 0.201 & 1.07 & 3.00 \\
Penrose 1{,}686 random & 2.4622 & 0.128 & 0.399 [0.383, 0.416] & localized & 0.0220 & 0.042 & -- & -- \\
\hline\end{tabular}
\end{table}

\noindent\textbf{\thesection.3 Elastic anisotropy along phason paths.} At zero load the elastic tensor separates into the isotropic parts $T_0$ and $T_{\mathrm b}$, a twofold part $R_1e^{2i\Phi_1}$ and a fourfold part $R_0e^{4i\Phi_0}$, with $c_T(\phi)=T_0-R_0\cos4(\Phi_0-\phi)$. Here $R_0=|R_0|\ge0$ is the amplitude and $\Phi_0$ the phase of the fourfold part, and an argument $(0)$ marks the value at zero load. Along $B_1$ and $B_2$ the amplitude $|R_0|$ grows linearly in the phason amplitude, with exponents 1.000 and 0.991 and coefficients $|R_0|/|\delta|$ of 3.23--3.31 and 5.76--6.24 in units of $10^{-3}EA/\ell$. Along $E_{2a}$ and $E_{2\mathrm{diag}}$ the same amplitude is approximately quadratic on single cuts, with exponents 2.02 and 1.88 at one fixed window offset and two elements per edge. On those paths $|R_1|$ is linear instead, with exponents 0.98 and 0.96 and $|R_1|/|\delta|$ of 0.23--0.26 and 0.20--0.25 in units of $EA/\ell$. The zero-load tensor therefore displays the $D_8$ channels of Section~\ref{sec:rep} directly. Cross terms stay small at 12/17, where $|R_1|$ on the fourfold paths is 0.6\% and 2.5\% of its value on the matched twofold paths, and the modulus of the offset-averaged $R_0e^{4i\Phi_0}$ on $E_{2a}$ is 6.3\% of its $B_1$ value.

Under load the magnitude of this response changes. On $B_1$ 12/17, in threshold units $T_0(0)=1.364$ against $c_0=0.800$, and the slope $\partial\tau/\partial p=-1.730$ at the threshold combines $-1$ from the geometric term with $-0.730$ of internal softening. The zero-load amplitude therefore does not determine the fourfold splitting, because $|h_4|/|R_0(0)|$ ranges over 0.13--0.31 along the Pell path from 2/3 to 29/41. Both factors of the first-order shift contribute: the fourfold amplitude of the loaded transverse stiffness at the threshold is 0.53, 0.37 and 0.44 of $|R_0(0)|$ at 5/7, 12/17 and 29/41, and it is divided by the slope 1.730. The root of the acoustic tensor of the loaded tangent reproduces $|h_4|$ within 0.15\% for $q\ge7$ and within 1.7\% over all 18 cells of the four paths at one window offset. This agreement validates the acoustic-root reconstruction of the splitting. The direct first-order estimate of the lemma of Section~\ref{sec:rep}.2 differs from the fitted amplitude by 28.4\% at $B_1$ 2/3 and by 5.3\% at $B_2$ 1/1. Both are coarse cells, of 41 and 24 vertices. Toward the quasicrystal the difference falls to 0.02\%, 0.09\% and 0.008\% at $B_1$ 5/7, 12/17 and 29/41, and to 1.2\%, 0.18\% and 0.01\% at $B_2$ 2/3, 5/7 and 12/17.

\noindent\textbf{\thesection.4 Load path dependence.} Each stress state keeps the macroscopic stress prescribed, with a residual below $10^{-11}$, and uses sixteen long-wave directions, $\Gamma$ and $(\tfrac12,\tfrac12)$. A check with 64 directions bounds the resulting grid bias at 0.44\%. Elastic isotropy does not imply an isotropic uniaxial threshold. At 12/17 the uniaxial threshold runs from 0.888 along a strut family to 1.006 midway between families, a peak-to-peak variation of 12.66\% of its directional mean. Its eightfold harmonic is 0.0589, 0.0589 and 0.0589 at 5/7, 12/17 and 29/41, so it persists toward the quasicrystal. The Penrose cell with 1{,}686 vertices shows the tenfold counterpart, with amplitude 0.0245 and variation 5.45\%. The same holds for the fracture strength of isotropic 2D lattices \cite{fleck_micro-architectured_2010} and the yield stress of elastically isotropic truss lattices \cite{tancogne-dejean_elastically-isotropic_2018}. A uniaxial stress is itself a twofold tensor, which brings a direction-dependent prestress that hydrostatic stress does not, so the selection rule of Section~\ref{sec:rep} no longer applies. At 5/7 the twofold harmonic is $6.5\times10^{-4}$ on $E_{2a}$ over five distinct cuts against $9.4\times10^{-5}$ on $B_1$, and the fourfold harmonic is $4.1\times10^{-4}$ against $2.5\times10^{-3}$. The $B_1$ fourfold harmonic stays linear, with exponent 1.01 from 5/7 to 29/41. Both harmonics remain far below the eightfold term.

Random tilings respond differently across this load space. At 12/17 the random to ordered ratio is 0.565 [0.525, 0.597] under hydrostatic stress and 0.837 [0.801, 0.868] averaged over uniaxial directions, with 8 tilings. The Penrose cell with 644 vertices gives 0.535 [0.500, 0.572] and 0.792 [0.760, 0.827]. Biaxial states interpolate between these limits, with 12/17 ratios of 0.622, 0.692 and 0.773 at $\sigma_2/\sigma_1=0.75$, 0.5 and 0.25 along a strut family. Pure shear gives 0.930 along a strut family and 0.701 at 22.5$^\circ$. The 32 states are uniaxial stress in 16 directions, 11.25$^\circ$ apart, biaxial stress at $\sigma_2/\sigma_1=0.75$, 0.5, 0.25, $-0.5$ and $-1$ (pure shear), each at 0, 22.5$^\circ$ and 45$^\circ$ to a strut family, and hydrostatic stress. The hydrostatic ratio is the lowest of all 32 states in both classes, so pressure produces the largest reduction (Fig.~\ref{fig:design}(b)), as it does for the yield strength of imperfect honeycombs \cite{chen_effect_1999}. Single random tilings also lose the eightfold pattern, with uniaxial variation of 9.5--37.9\% at 12/17. Their weakest uniaxial direction reaches 0.797 [0.737, 0.851] of the ordered weakest direction. The long-wave sampling returns the lowest threshold in all 448 ordered states, pooled over the ordered cells and offsets of both classes, in all 256 random states at 12/17, and in 235 of 256 random Penrose states. For the random tilings this is the localized mode of Fig.~\ref{fig:disorder}(a) of the main text, which is flat in wavevector.

\noindent\textbf{\thesection.5 Strut and node scatter.} Each edge, or each joint coordinate, receives an independent standard normal draw $\xi$ conditioned on $|\xi|\le3$, and the same draws apply at every scatter level $\sigma$, the standard deviation before truncation. Modulus scatter multiplies $EA$ and $EI$ by $g=1+\sigma\xi$, and thickness scatter multiplies $EA$ by $g$ and $EI$ by $g^3$. Node scatter displaces each joint coordinate by $\sigma\ell\xi$, with edges straight between joints and the cell fixed. Each level holds 48 realizations and each flip level 24, and Table~\ref{tab:design-mc} compares these threshold losses with those caused by tile flips. Scatter in strut section and modulus lowers the threshold far less than tile disorder (Fig.~\ref{fig:design}(c)). A modulus scatter of 10\% lowers it by less than 1\% in each cell of Table~\ref{tab:design-mc}, and a thickness scatter of 10\% by several times more, because $EI$ scales with $g^3$. On the 12/17 frame these threshold losses are \tDesMod\% and \tDesThick\%, whereas equilibrated flips lower the mean threshold by \tDesFlip\%, about \tDesRatio{} times the loss caused by 10\% modulus scatter. Equilibrated tile disorder exceeds both 10\% scatters, by factors of 28.6--75 over modulus scatter and 5--11 over thickness scatter across the six cells computed, the three of Table~\ref{tab:design-mc} with Pell 5/7, an $E_{2a}$ 12/17 cell and a Penrose cell of 644 vertices. Flip levels count moves on a fixed cell, so 100 flips lower the threshold by 2.15\% at 12/17 and by 0.11\% at 29/41, and flip levels compare between cells only at equal flip fraction. A single flip can raise or lower the threshold, and at 12/17 \flipOneRaise{} of \flipOneN{} single-flip trials raise it while \flipOneLower{} lower it.

Node scatter raises the linear threshold instead of lowering it. A scatter of 5\% raises it by 2.46\% at 12/17, and the mean shear modulus rises with it by 12\% while the bulk modulus $K$ falls by 11\%. These frames carry no initial bow, so this rise concerns the linear threshold alone and not the post-buckling response.

The fourfold splitting survives small scatter in the ensemble mean, whereas it fades in single specimens. On $B_1$ 5/7 the 95\% confidence interval of $\langle\mathrm{Re}\,h_4\rangle$ contains the unperturbed value for all three kinds of scatter up to 2\%. At 5\% and 10\% thickness scatter this mean is 0.85 [$-$0.61, 2.18] and $-$2.14 [$-$4.34, $-$0.02], against 2.29 unperturbed, in units of $10^{-3}$. The realization noise in $h_4$ grows with $\sigma$ and falls as $V^{-0.55}$ with the vertex count $V$ along the Pell path under modulus scatter. It equals the unperturbed $|h_4|$ at modulus scatter of 6.29\%, 1.95\% and 1.06\% for 5/7, 12/17 and 29/41, thickness scatter of 2.55\%, 0.67\% and 0.45\%, and node scatter of 1.15\%, 0.33\% and 0.18\%. On the $B_1$ cells the rms twofold amplitude $\langle|h_2|^2\rangle^{1/2}$ stays 98.6--2088 times below this noise, $\langle|h_4-\langle h_4\rangle|^2\rangle^{1/2}$, in line with the transverse contraction, which has no twofold term for any elastic tensor.

\begin{table}[htbp]\centering
\caption{Loss of $p_c$ in percent, with 95\% intervals, at $r/\ell=0.03$. Negative values are rises. An independent sample gives \lossIndHundred\% and \lossIndThousand\% for 100 and 1000 flips at 12/17.}\label{tab:design-mc}
\begin{tabular}{lccc}\hline
Level & AB 12/17 & AB 29/41 & Penrose, 1{,}686 vertices \\\hline
Modulus 1\% & 0.01 [0.00, 0.01] & 0.01 [0.01, 0.01] & 0.00 [0.00, 0.01] \\
Modulus 2\% & 0.03 [0.02, 0.05] & 0.03 [0.03, 0.03] & 0.02 [0.01, 0.04] \\
Modulus 5\% & 0.20 [0.17, 0.23] & 0.17 [0.16, 0.18] & 0.17 [0.14, 0.20] \\
Modulus 10\% & 0.77 [0.70, 0.83] & 0.66 [0.63, 0.68] & 0.68 [0.62, 0.73] \\
Thickness 1\% & 0.06 [0.04, 0.08] & 0.05 [0.04, 0.05] & 0.04 [0.02, 0.06] \\
Thickness 2\% & 0.20 [0.16, 0.24] & 0.15 [0.13, 0.16] & 0.15 [0.12, 0.18] \\
Thickness 5\% & 1.03 [0.93, 1.13] & 0.75 [0.71, 0.79] & 0.81 [0.74, 0.88] \\
Thickness 10\% & 4.10 [3.76, 4.48] & 4.81 [4.13, 5.54] & 4.56 [3.89, 5.31] \\
Node 0.5\% & $-$0.04 [$-$0.05, $-$0.03] & $-$0.03 [$-$0.03, $-$0.03] & $-$0.03 [$-$0.04, $-$0.02] \\
Node 1\% & $-$0.16 [$-$0.18, $-$0.14] & $-$0.12 [$-$0.13, $-$0.11] & $-$0.10 [$-$0.12, $-$0.08] \\
Node 2\% & $-$0.57 [$-$0.61, $-$0.53] & $-$0.47 [$-$0.49, $-$0.45] & $-$0.39 [$-$0.43, $-$0.36] \\
Node 5\% & $-$2.46 [$-$2.59, $-$2.33] & $-$2.30 [$-$2.35, $-$2.24] & $-$1.96 [$-$2.06, $-$1.86] \\
\hline
10 flips & 0.07 [0.06, 0.09] & 0.01 [0.01, 0.01] & 0.26 [0.24, 0.28] \\
30 flips & 0.22 [0.19, 0.25] & 0.03 [0.02, 0.03] & 0.70 [0.66, 0.74] \\
100 flips & 2.15 [1.46, 2.94] & 0.11 [0.10, 0.11] & 1.90 [1.80, 2.04] \\
300 flips & 14.64 [12.72, 16.61] & 1.32 [0.76, 1.98] & 10.13 [7.77, 12.63] \\
1000 flips & 26.24 [24.56, 28.04] & 10.47 [9.26, 11.77] & 26.36 [24.93, 27.92] \\
Equilibrated & 42.97 [41.42, 44.66] & 48.62 [47.33, 50.04] & 50.66 [48.60, 52.76] \\
\hline\end{tabular}
\end{table}

\noindent\textbf{\thesection.6 Yield estimate.} A first-fiber estimate compares the linear threshold with elastic yield in the linear prestress, with no plasticity, knockdown or node effect. With axial force $N$ and bending moment $M$ per unit pressure, the strut strain per unit pressure is $\varepsilon_e=|N|/EA+|M|c/EI$, with outer-fiber distance $c$. We evaluate it for a rectangular strut of the same $I/A$, with $c=\sqrt3r/2$. The circular strut of the frame model has $c=r$, which raises the bending term by $2/\sqrt3$ and the demand by at most 15.5\%. The yield pressure for yield strain $\varepsilon_y$ is $\varepsilon_y/\max_e\varepsilon_e$. Equating it with the threshold pressure $p_c\pi^2r^2/4$ defines the crossover slenderness $r^*$ in Table~\ref{tab:design-yield}, and the threshold is reached first below $r^*$. At $r/\ell=0.03$ ordered 12/17 reaches its threshold before yield for $\varepsilon_y$ above 0.31\%, and random 12/17 only for $\varepsilon_y$ above 1.11\%; for circular struts the ordered value becomes 0.309\%, with only the bending part of the demand scaled, and the random value is bounded by 1.19--1.28\%, and the tabulated $r^*$ hold for the rectangular strut. The random value combines a mean over twelve pressures with a mean over four demands, so it represents the ensemble and not an individual frame. Evaluated tiling by tiling over all 24 random tilings of Table~\ref{tab:design-map} at $r/\ell=0.03$, the rectangular first-fiber strain at the threshold is 1.13\% on average (0.92--1.40\%) for Ammann--Beenker and 1.36\% (1.09--1.82\%) for Penrose, and the circular strut, with a demand at most 15.5\% higher, lies within 0.92--2.11\% over both classes. The threshold therefore precedes first-fiber yield in all these random frames only for constituents with elastic yield strains above about 1.4--1.8\%, and stiff metals require more slender struts. These yield strains are first-fiber estimates at the linear threshold, not yield conditions at the large rotations of the nonlinear folds of Section~\ref{sec:nonlinear}.3. Random tilings therefore cross over at lower slenderness, with $r^*=0.015$ against 0.024 at $\varepsilon_y=0.2$\%, because peak demand rises by a factor of 6.4 while the threshold falls by 1.8. Ordered Penrose frames also cross early, because bending raises their peak demand to 4.43 against an axial peak of 1.95. Peak demand in random tilings is an extreme value that grows with cell size, from 11.2 at 1{,}393 vertices to 13.9 at 8{,}119 over 24 tilings each, so the random rows apply at the cell sizes stated. These estimates concern frames whose first instability is a beam mode. Beyond yield the ranking may differ, because designed polycrystal-like boundaries strengthen strut lattices against post-yield collapse \cite{pham_damage-tolerant_2019} and disorder can mitigate strain localization \cite{zaiser_disordered_2023}.

\begin{table}[htbp]\centering
\caption{Crossover slenderness $r^*$ between the linear threshold and first-fiber yield, with peak strain demand at $r/\ell=0.03$. Random rows hold 1{,}393 and 1{,}686 vertices, with demand averaged over four and six tilings. All entries use the equivalent rectangular strut, $c=\sqrt3r/2$, and strains per unit dimensionless pressure with $EA=\ell=1$. Entries outside the computed range of $r$ are given as bounds.}\label{tab:design-yield}
\begin{tabular}{lcccccc}\hline
Frame & Demand & $\varepsilon_y=0.2\%$ & 0.5\% & 1\% & 2\% & 5\% \\\hline
Hexagonal & 1.73 & 0.047 & 0.074 & $>0.10$ & $>0.10$ & $>0.10$ \\
Kagome & 1.15 & 0.040 & 0.064 & 0.091 & $>0.10$ & $>0.10$ \\
Square & 1.00 & 0.038 & 0.061 & 0.086 & $>0.10$ & $>0.10$ \\
Rhombille & 0.87 & 0.034 & 0.053 & 0.076 & $>0.10$ & $>0.10$ \\
Triangular & 0.58 & 0.023 & 0.037 & 0.052 & 0.073 & $>0.10$ \\
AB 12/17 ordered & 1.73 & 0.024 & 0.038 & 0.054 & 0.076 & $>0.10$ \\
AB 12/17 random & 11.04 & 0.015 & 0.022 & 0.029 & 0.038 & 0.055 \\
Penrose 1{,}686 ordered & 4.43 & $<0.015$ & 0.023 & 0.034 & 0.050 & 0.084 \\
Penrose 1{,}686 random & 15.78 & $<0.015$ & 0.020 & 0.026 & 0.035 & 0.053 \\
\hline\end{tabular}
\end{table}

\section{Missing and bowed struts}\label{sec:defects}
The scatter of Section~\ref{sec:design} leaves all struts present and straight, so missing and bowed struts are ranked against tile disorder in the same way, with all results elastic and all frames rigid-jointed. The loss $D$ of a frame with removed struts is measured at equal density, by comparing it with the intact frame of the slenderness that gives the same relative density. Since the critical stress scales as $p_c(r/\ell)^3$ in these units, $1-D=(1-L_{\mathrm{raw}})/(1-f)^3$ for a removed fraction $f$ and raw loss $L_{\mathrm{raw}}$, evaluated with the actual removed fraction $f=k/N_e$, for $k$ of the $N_e$ struts of the cell removed, and unrounded pressures.

\noindent\textbf{\thesection.1 Missing struts.} On the ordered 12/17 frame at slenderness 0.03, removing 1\%, 2\%, 5\% and 10\% of the struts at random gives $D$ of 4.4\%, 11.1\%, 25.8\% and 38.9\%, with 95\% intervals of 3.0--6.2\%, 9.3--13.1\%, 24.1--27.8\% and 35.0--43.2\%, compared with 43.0\% for equilibrated flips. Each level comprises 48 realizations, except 12 at 10\%. Removing 0.5\% gives $D$ of 1.6\% (95\% interval 0.7--3.0\%). The raw loss without the density correction is 7.3\%, 16.3\%, 36.4\% and 55.5\% and equals the flip loss near 6.7\%. Removing one strut lowers the threshold by 0.14\% before density correction and by 0.035\% at equal density. The gap to the flip loss narrows as struts are removed, since $D$ passes half of the flip loss near 4.1\% removal but stays below it through 10\%. Missing struts cost more than section and modulus scatter (Fig.~\ref{fig:design}(c)), as removed walls rank above cell-shape disorder in honeycombs \cite{chen_effect_1999,silva_effects_1997}. The Pell 5/7 and Penrose cells give the same outcome. The same removal lowers the bulk modulus by 23\%, 42\%, 74\% and 92\%.

\noindent\textbf{\thesection.2 Size and slenderness.} The ranking depends on both size and slenderness. At 29/41, with 8{,}119 vertices, and 5\% removed, $D$ is 38.8\% over 12 realizations, against 48.6\% for flips, so it reaches 0.80 of the flip loss rather than 0.60. Across slenderness 0.015, 0.03, 0.06 and 0.10, in the first 12 of the 48 realizations of Section~\ref{sec:defects}.1, $D$ at 5\% is 32.6\%, 24.0\%, 21.7\% and 23.2\%, against flip losses of 54.1\%, 43.3\%, 24.6\% and 13.8\%, so the order reverses at slenderness 0.10. The difference between the losses from tile disorder and from missing struts therefore decreases as the struts become stockier and as the cell grows.

\noindent\textbf{\thesection.3 Bowed struts.} Stress-free half-sine bows with random sign per edge are imposed at four elements per edge, with eight realizations per amplitude. Bows of 1\% and 3\% of the strut length lower the pressure at an edge chord rotation of 0.05~rad by 0.23\% and 4.9\%. In the same measure, the mean loss of two random tilings is 61\%. At the tested amplitudes, tile disorder therefore produces a larger loss than modulus scatter, thickness scatter and half-sine bows. The bow comparison uses the pressure at an edge chord rotation of 0.05~rad and two random tilings. Bow affects bulk stiffness far more, with losses of about 6\% and 37\% at these amplitudes, computed at 16 elements per edge on two realizations. The polygon discretization of the bow leaves errors of 1.7\% and 3.0--3.3\% against exact references at 16 elements, and these errors fall with refinement. For a bar with an integer number of sine waves, Symons and Fleck \cite{symons_imperfection_2008} derive $k/k_0=(1+6e^2)^{-1}$ in the small-slope limit, where $e=w_0/t$ is the waviness amplitude over the strut thickness and $k_0$ the straight-bar stiffness. This bar result does not directly predict the bulk modulus of our frames with half-sine bows.

\section{Patch content at fixed internal-space variance}\label{sec:intervention}
In the test cells of Section~\ref{sec:dis}.3 the forbidden-patch fraction ranks the isotropic loss of periodic cells, with a sector dependence discussed in Section~\ref{sec:intervention}.4. Penalized flips reduce forbidden-patch content at fixed internal-space variance and are compared with unbiased random tilings of the same cell, while periodic pairs provide a complementary comparison at matched vertex count, phason amplitude and phason sector. All linear thresholds use the frame operator of Section~\ref{sec:methods}, with two elements per edge throughout except for the Penrose disordered tilings, which use four.

\noindent\textbf{\thesection.1 Penalized tilings.} The flip Monte Carlo of Section~\ref{sec:methods} samples the weight $W=\exp[-\beta N_f-\mu V(s-s^*)^2/2]$ on the flip component of the canonical tiling. Here $N_f$ is the number of vertices whose radius-two patch is absent from the quasicrystal, $V$ the number of vertices, $s$ the internal-space variance and $s^*$ its target. Proposals choose a vertex uniformly and apply the legality test of the unbiased sampler, so they are symmetric, and Metropolis acceptance on $W$ gives detailed balance with respect to $W$. The penalized ensembles use $\beta=\pzBetaAb$ for Ammann--Beenker and \pzBetaPen{} for Penrose, $\mu=\pzKappa$, and $s^*$ equal to the mean variance of the unbiased ensemble of the same cell. Each holds \pzN{} fixed-length penalized chains from the canonical tiling, and each unbiased ensemble holds \pzN{} random tilings (Table~\ref{tab:pz-match}). In all three cells the penalized and unbiased ensembles differ by at most \pzMoneMax\% in variance and by at least 0.58 in patch fraction. Across the three cells the penalty reduces the patch fraction from \pzPhiUmin--\pzPhiUmax{} to \pzPhiLmin--\pzPhiLmax, and at the same variance it raises the maximum phason-gradient excess $x$ by \pzXupMin--\pzXupMax\%.

\begin{table}[htbp]\centering
\caption{Matching of the penalized (P) and unbiased (U) ensembles. Sweeps are per vertex. The variance is the mean internal-space variance of the unbiased ensemble, which the penalized chains target, and its mismatch is the relative difference of the two ensemble means. $\phi_2$ is the forbidden-patch fraction and $x$ the phason-gradient excess of Section~\ref{sec:methods}, as ensemble means.}\label{tab:pz-match}
\begin{tabular}{lcccccc}\hline
Cell & Vertices & Sweeps, P / U & Variance & Mismatch (\%) & $\phi_2$, P / U & $x$, P / U \\\hline
Ammann--Beenker 12/17 & \pzVAb & \pzSweepLAb{} / \pzSweepUAb & \pzVarAb & \pzMoneAb & \pzPhiLAb{} / \pzPhiUAb & \pzXLAb{} / \pzXUAb \\
Ammann--Beenker 29/41 & \pzVAbL & \pzSweepLAbL{} / \pzSweepUAbL & \pzVarAbL & \pzMoneAbL & \pzPhiLAbL{} / \pzPhiUAbL & \pzXLAbL{} / \pzXUAbL \\
Penrose & \pzVPen & \pzSweepLPen{} / \pzSweepUPen & \pzVarPen & \pzMonePen & \pzPhiLPen{} / \pzPhiUPen & \pzXLPen{} / \pzXUPen \\
\hline\end{tabular}
\end{table}

\noindent\textbf{\thesection.2 Thresholds at equal variance.} Penalized flips that cut the patch fraction at equal variance lower the mean linear threshold in all three cells, from \pzUmin--\pzUmax{} to \pzLmin--\pzLmax{} of the ordered value (Table~\ref{tab:pz-result}). The effect $\Delta$ is the difference of the ensemble means divided by the ordered threshold $p_{\mathrm{ord}}$ of the same cell, offset and discretization. Two further comparisons at equal variance agree in sign, with 12 tilings in each additional ensemble. Against unbiased tilings restrained to the same variance by the same $\mu$, $\Delta$ is \pzURAb{} [\pzURAbLo, \pzURAbHi] at 12/17 and \pzURPen{} [\pzURPenLo, \pzURPenHi] for Penrose. With both ensembles restrained to a lower variance, \pzLowVarAb{} at 12/17 and \pzLowVarPen{} for Penrose, $\Delta$ is \pzLowAb{} [\pzLowAbLo, \pzLowAbHi] and \pzLowPen{} [\pzLowPenLo, \pzLowPenHi]. Matched instead on accepted flips, numbering half the vertex count, the penalized chains at 12/17 and for Penrose reach a variance of only \pzFlipVarLAb{} and \pzFlipVarLPen{} against \pzFlipVarUAb{} and \pzFlipVarUPen, and keep \pzFlipRatioLAb{} and \pzFlipRatioLPen{} of the ordered threshold. Their $\Delta$ of +\pzFlipAb{} and +\pzFlipPen{} therefore measures a smaller departure from order and not patch content at equal disorder.

\begin{table}[htbp]\centering
\caption{Linear thresholds and mode location of the penalized ensembles. Thresholds are ensemble means relative to $p_{\mathrm{ord}}$. Enrichment uses the vertex weights of Section~\ref{sec:intervention}.3, including rotations and the assignment of interior-node weights, as a mean over penalized tilings with its 95\% interval. Peaks counts the penalized tilings whose largest vertex weight lies on a forbidden vertex, with the chance expectation $\sum_i\phi_{2,i}$, summed over the penalized tilings $i$, in parentheses. Thresholds, differences, enrichment and peaks use 24 tilings per ensemble. The standardized coefficients describe conditional correlations only and come from the regression ($N=144$, 48 and 144) of the threshold on $\phi_2$, variance and $x$ over all ensembles of the cell, which pools different variance levels at 12/17 and for Penrose. At 29/41 it pools the penalized and unbiased ensembles at equal variance.}\label{tab:pz-result}
\begin{tabular}{lccccccc}\hline
Cell & Penalized & Unbiased & $\Delta$ [95\%] & Enrichment & Peaks & $x$ coefficient & $\phi_2$ coefficient \\\hline
12/17 & 0.479 & 0.595 & \pzDAb{} [\pzDAbLo, \pzDAbHi] & \pzEnrAb{} [\pzEnrAbLo, \pzEnrAbHi] & \pzPeakAb{} (\pzPeakExpAb) & \pzOlsXAb{} [\pzOlsXAbLo, \pzOlsXAbHi] & \pzOlsPhiAb{} [\pzOlsPhiAbLo, \pzOlsPhiAbHi] \\
29/41 & 0.376 & 0.519 & \pzDAbL{} [\pzDAbLLo, \pzDAbLHi] & \pzEnrAbL{} [\pzEnrAbLLo, \pzEnrAbLHi] & \pzPeakAbL{} (\pzPeakExpAbL) & \pzOlsXAbL{} [\pzOlsXAbLLo, \pzOlsXAbLHi] & \pzOlsPhiAbL{} [\pzOlsPhiAbLLo, \pzOlsPhiAbLHi] \\
Penrose & 0.445 & 0.511 & \pzDPen{} [\pzDPenLo, \pzDPenHi] & \pzEnrPen{} [\pzEnrPenLo, \pzEnrPenHi] & \pzPeakPen{} (\pzPeakExpPen) & \pzOlsXPen{} [\pzOlsXPenLo, \pzOlsXPenHi] & \pzOlsPhiPen{} [\pzOlsPhiPenLo, \pzOlsPhiPenHi] \\
\hline\end{tabular}
\end{table}

\noindent\textbf{\thesection.3 Localization and gradient coordinate.} At matched variance the penalty lowers the patch fraction and raises the phason-gradient excess $x$ of Section~\ref{sec:methods}, the latter by \pzXupAb, \pzXupAbL{} and \pzXupPen\% (Table~\ref{tab:pz-match}). Across the variance-matched ensembles the two move together, so these data do not attribute the fall of the linear threshold to either one. The regression gives $x$ the larger standardized coefficient (Table~\ref{tab:pz-result}), but at 12/17 and for Penrose it pools different variance levels, and the coefficient on $x$ mainly reflects the near-ordered additional ensembles. Within the penalized ensembles the linear threshold does not fall with the surviving patch fraction. The rank correlations are positive in all three cells, \pzRhoPhiAb, \pzRhoPhiAbL{} and \pzRhoPhiPen, and resolved only at 29/41. The critical mode of the penalized tilings localizes on the remaining forbidden vertices. For these statistics each tiling vertex $a$ receives the weight $|u_{x,a}/\ell|^2+|u_{y,a}/\ell|^2+|\theta_a|^2$ of its own node, with $\theta_a$ the nodal rotation, plus the weight of the interior nodes nearer to it, a midpoint being split equally between its two ends. After normalization the enrichment, the total weight on forbidden vertices divided by their vertex fraction, is \pzEnrMin--\pzEnrMax{} across the three ensembles. The largest vertex weight lies on a forbidden vertex in \pzPeakAb, \pzPeakAbL{} and \pzPeakPen{} tilings, against chance expectations of \pzPeakExpAb, \pzPeakExpAbL{} and \pzPeakExpPen. Unbiased tilings carry forbidden patches at nearly every vertex, so this count is uninformative for them. The exponential relation of Section~\ref{sec:dis}.2, with $c=\tTwoC$, predicts penalized-to-unbiased ratios of \pzLawPredAb, \pzLawPredAbL{} and \pzLawPredPen, against observed \pzLawObsAb, \pzLawObsAbL{} and \pzLawObsPen. It thus gives the sign and overpredicts the size of the fall, at mean $x$ above the largest fitted value of \pzXfitMax. At 12/17, 29/41 and for Penrose, the penalized tilings are also stiffer in bulk, with a bulk modulus at $EA=1$ and unit edge length of \pzKAb, \pzKAbL{} and \pzKPen{} against \pzKUAb, \pzKUAbL{} and \pzKUPen, and their peak strut demand is higher, \pzDemAb, \pzDemAbL{} and \pzDemPen{} against \pzDemUAb, \pzDemUAbL{} and \pzDemUPen. The largest compressive edge force $n_{\max}$ rises from 4.92 to 6.32 at 12/17, from 5.84 to 7.58 at 29/41 and from 5.90 to 6.57 for Penrose, by 29, 30 and 11\%, while the per-tiling product $p_cn_{\max}$ averages $2.38\pm0.12$ against $2.33\pm0.16$, $2.22\pm0.08$ against $2.42\pm0.15$, and $2.31\pm0.23$ against $2.43\pm0.14$, with standard deviations across tilings. For the penalized 29/41 ensemble the forces are evaluated for the 23 of its 24 tilings that are reproduced exactly from their flip sequences. The lower threshold thus follows the higher force concentration, as in Section~\ref{sec:dis}.5. At fixed internal-space variance, these penalized flips lower both patch content and the linear threshold.

\noindent\textbf{\thesection.4 Periodic pairs.} Periodic cells are drawn from the enumeration of Section~\ref{sec:dis}.3, excluding its test cells. Within each of its six amplitude bins, pairs differ by at most 5\% in amplitude and in vertex count and by at least 0.05 in patch fraction at the window offset used for selection, and are taken in order of decreasing difference. The sector-matched set also limits the difference in the fraction of the squared phason amplitude carried by each irreducible component, to 0.10 for $B_1$ and $B_2$, to 0.10 for the Penrose $E_2$ component and to 0.02 for the Penrose $E_4$ component carried by the sum coordinate of the lift, called diagonal below. The outcome is the angular mean $c_0$ averaged over three window offsets, and $\Delta c_0=c_0(\text{low patch})-c_0(\text{high patch})$. In the sector-matched Ammann--Beenker pairs the low-patch member has the higher $c_0$ on average (Table~\ref{tab:pz-pairs}). The Penrose pairs give the same sign, but their 95\% interval only just excludes zero and their effect lies below the offset scatter, so it is consistent in sign without being resolved beyond that scatter. Without the sector match, the low-patch members of the Ammann--Beenker pairs lie almost entirely in the $B_1$ sector and the high-patch members outside it, and the Penrose pairs split on the diagonal $E_4$ sector, which the high-patch members carry and the low-patch members do not. Their effects are \pzBratioAb{} and \pzBratioPen{} times the sector-matched values, but their patch-fraction differences are also larger, \pzBdnAbP{} against \pzBdnAbS{} and \pzBdnPenP{} against \pzBdnPenS. Per unit patch-fraction difference, assuming a linear response, the Ammann--Beenker effect is 2.46 unmatched and 2.37 matched, and the Penrose effect 2.36 and 1.19, in percent of the ordered threshold, the latter not resolved beyond the offset scatter.

\begin{table}[htbp]\centering
\caption{Periodic pairs with lower and higher patch content. $\Delta\phi_2$ is the mean patch-fraction difference at the three window offsets of the outcome. $\Delta c_0$ is given as a percentage of the ordered threshold, 0.79984 for Ammann--Beenker and 0.8106 for Penrose. The last column divides the mean $\Delta c_0$ by the median standard deviation of $c_0$ between window offsets.}\label{tab:pz-pairs}
\begin{tabular}{lccccc}\hline
Set & Pairs & $\Delta\phi_2$ & $\Delta c_0$ (\%) [95\%] & Positive pairs & $\Delta c_0$ / offset scatter \\\hline
Ammann--Beenker, sector-matched & \pzBnAbS & \pzBdnAbS & \pzBAbS{} [\pzBAbSLo, \pzBAbSHi] & \pzBposAbS & \pzBoffAbS \\
Penrose, sector-matched & \pzBnPenS & \pzBdnPenS & \pzBPenS{} [\pzBPenSLo, \pzBPenSHi] & \pzBposPenS & \pzBoffPenS \\
Ammann--Beenker, sector not matched & \pzBnAbP & \pzBdnAbP & \pzBAbP{} [\pzBAbPLo, \pzBAbPHi] & \pzBposAbP & \pzBoffAbP \\
Penrose, sector not matched & \pzBnPenP & \pzBdnPenP & \pzBPenP{} [\pzBPenPLo, \pzBPenPHi] & \pzBposPenP & \pzBoffPenP \\
\hline\end{tabular}
\end{table}

\noindent\textbf{\thesection.5 Nonlinear paths.} Six penalized and six unbiased 12/17 tilings, and three of each for Penrose, are followed with the corotational solver of Section~\ref{sec:methods} at two elements per edge and with no imperfection. Each path runs up to 1.5 times the linear threshold of its tiling, or to a largest element chord-angle change of 0.6~rad relative to the mean nodal rotation, or until the pressure falls below 0.02 after more than five steps. Because this pressure limit scales with each linear threshold, it ends penalized paths at lower absolute pressure. Paths that reach this limit without a fold are continued to an absolute pressure of 0.65 for Ammann--Beenker and 0.55 for Penrose, or to the same 0.6~rad element limit; all pressures are in units of $\pi^2EI/\ell^3$. A first fold then occurs on five of six penalized and five of six unbiased 12/17 paths and on all three Penrose paths of each ensemble; one path in each 12/17 ensemble reaches the rotation limit without a fold, at 0.553 and 0.529. Bounding these two paths between their end pressure and 0.65, the mean first-fold pressure lies in $[0.551,0.568]$ for the penalized and $[0.542,0.563]$ for the unbiased 12/17 tilings, so the sign of the difference is not resolved. For Penrose the penalized mean, 0.445, exceeds the unbiased mean, 0.398, over three paths each. One penalized Penrose path passes a near-bifurcation at $p\approx0.383$, and its first fold is 0.508 to 0.509 for two continuation step sizes, so folds are quoted to three decimals. The lower linear threshold of the penalized tilings therefore does not carry over to a lower first fold. Relative to each tiling's own two-element linear threshold, the first folds of the five folded paths lie at 1.01--1.77 for the penalized and 1.06--1.14 for the unbiased 12/17 ensembles, and the two paths without a fold end above 1.19 and 1.27. For Penrose the folds lie at 1.12--1.64 and 0.98--1.06, one unbiased path folding just below its linear threshold. The pressure at a largest element chord rotation of 0.05~rad is \pzRotLAb{} for penalized against \pzRotUAb{} for unbiased tilings at 12/17, and \pzRotLPen{} against \pzRotUPen{} for Penrose. In the sector-matched pair with the largest patch difference, the Ammann--Beenker members do not fold within this range, and the Penrose members fold at \pzBfoldLo{} (low patch) and \pzBfoldHi{} (high patch).

\noindent\textbf{\thesection.6 Numerical checks.} Detailed balance of the penalized sampler is verified on two small disks whose flip component is enumerated completely. On every directed edge, \pzEdgesAb{} edges over \pzEdgeStatesAb{} states for Ammann--Beenker and \pzEdgesPen{} over \pzEdgeStatesPen{} for Penrose, each flip stays in the enumerated component, reverses to its start, and updates $N_f$, $s$ and the fraction of moved vertices exactly. On \pzAccEdges{} random edges per disk at $\beta=\pzAccBeta$ and $\mu=\pzKappa$ the measured acceptance matches $\min(1,W'/W)$, with root-mean-square $z$ of \pzZrmsAb{} and \pzZrmsPen{} and none beyond 4, which tests the symmetric proposal and the acceptance rule that make up detailed balance. At zero penalty the sampler reproduces the unbiased sampler, and the patch census matches that of Section~\ref{sec:dis}.3 on all shared cells. An independent implementation with a circular section reproduces the thresholds of \pzXcRerunN{} disordered tilings within $\pzXcRerun$ and those of both members of the two largest sector-matched pairs, four periodic cells, within $\pzXcB$.

\section{Background}\label{sec:context}
\textbf{Ordered patches and the quasicrystal.} In a disordered frame, large ordered patches can cap the pressure stability when their unstable modes localize and their interior prestress approaches that of the crystal \cite{nam_ordered_2026}. For a random-tiling ensemble this bound requires periodic patches of arbitrarily large size with positive probability, together with that prestress condition. A quasicrystal excludes arbitrarily large patches of any fixed periodic tiling, because repeated translation along a periodic direction produces an unbounded internal lift, whereas the lifts of the quasicrystal remain inside a bounded acceptance window \cite{baake_guide_2002,baake_guide_2016}. The ordered-patch bound therefore does not apply to the quasicrystalline frame.

\textbf{Periodic coefficients and imperfections.} The published buckling coefficients for rigid-jointed lattices cover periodic geometries \cite{haghpanah_buckling_2014}. Departures from the ideal geometry usually degrade architected lattices \cite{symons_imperfection_2008,silva_effects_1997,glaesener_predicting_2023}, although designed or random disorder can also raise their resilience \cite{pham_damage-tolerant_2019,zaiser_disordered_2023}.

\textbf{Phason coordinates.} The higher-dimensional lattice separates uniform phason strain from local disorder at fixed mean slope \cite{baake_guide_2016,socolar_phonons_1986,hu_symmetry_2000}. Undecorated Ammann--Beenker tiles admit slopes beyond the quasicrystalline one, and no finite set of weak local rules enforces that slope \cite{bedaride_no_2015}.

\textbf{Locked phasons.} The locked-phason picture associates matching-rule violations with a scalar free-energy cost linear in phason amplitude \cite{socolar_phonons_1986}. In a Penrose tiling model with matching-rule energy the cost is linear only at zero temperature and quadratic at small strain otherwise \cite{tang_equilibrium_1990}, and simulations of a decagonal quasicrystal support the unlocked random-tiling regime \cite{kiselev_confirmation_2012}. A scalar cost carries no direction, so it cannot by itself produce the directional selection of Section~\ref{sec:rep}.

\textbf{Disorder and weak spots.} Disorder is known to create weak spots at which instability sets in below the load of the ordered structure \cite{zaiser_disordered_2023}, and in random tilings of the same tiles the critical mode is likewise a localized beam deformation (Section~\ref{sec:dis}).

\end{document}